\pdfoutput=1
\RequirePackage[T1]{fontenc}
\documentclass[journal,10pt]{IEEEtran}
\newif\ifChinese
\Chinesefalse
\usepackage[utf8]{inputenc}
\usepackage[T1]{fontenc}
\usepackage{amsmath,amssymb,amsthm,mathtools,bm}
\usepackage{booktabs,array,tabularx}
\usepackage{graphicx}
\usepackage{algorithm,algpseudocode}
\usepackage[hidelinks]{hyperref}
\usepackage{bookmark}
\hypersetup{pdfsubject={v1.9}}
\newcommand{\F}{\mathbb F}
\providecommand{\C}{}
\renewcommand{\C}{\mathcal C}
\newcommand{\GL}{\operatorname{GL}}

\newcommand{\ord}{\operatorname{ord}}
\newcommand{\rk}{\operatorname{rank}}

\newtheorem{theorem}{Theorem}
\newtheorem{proposition}{Proposition}
\newtheorem{corollary}{Corollary}
\newtheorem{lemma}{Lemma}
\theoremstyle{definition}

\newtheorem{example}{Example}
\newtheorem*{remark}{Remark}
\allowdisplaybreaks[2]

\hypersetup{pdftitle={Quotient-Linear MRD Codes on Circular-Shift Registers},pdfauthor={Ziyang Chen, Zongpeng Li, Zhe Zhai, Qifu Tyler Sun},pdflang={en}}
\title{Quotient-Linear MRD Codes on Circular-Shift Registers}
\author{Ziyang~Chen, Zongpeng~Li,~\IEEEmembership{Senior~Member,~IEEE}, Zhe~Zhai, and Qifu~Tyler~Sun,~\IEEEmembership{Member,~IEEE}\thanks{Z.~Chen is with the Institute for Network Sciences and Cyberspace, Tsinghua University, Beijing 100084, China (e-mail: \mbox{chenziya22@mails.tsinghua.edu.cn}).}\thanks{Z.~Li is with the Institute for Network Sciences and Cyberspace, Tsinghua University, Beijing 100084, China, and also with the Quan Cheng Laboratory, Jinan 250103, China (e-mail: \mbox{zongpeng@tsinghua.edu.cn}).}\thanks{Z.~Zhai is with the School of Computer and Information Engineering, Tianjin Chengjian University, Tianjin 300384, China (e-mail: \mbox{zhaizhe199805@163.com}).}\thanks{Q.~T.~Sun is with the School of Computer and Communication Engineering, University of Science and Technology Beijing, Beijing 100083, China (e-mail: \mbox{qfsun@ustb.edu.cn}).}}
\begin{document}
\maketitle
\begin{abstract}
We develop a unified theory of quotient-linear maximum rank distance (MRD) codes on a fixed length-\(L\) circular-shift register over \(\mathbb F_q\). Under any identity- and product-preserving linear interface, packets form a quotient algebra \(\mathbb F_q[x]/(h)\) for a unique monic divisor \(h\mid x^L-1\). For \(1\le k<n\), a quotient-linear MRD code carrying \(k\) packets of size \(J=\deg h\) at minimum rank distance \(n-k+1\) exists if and only if every irreducible factor of \(h\) has degree at least \(n\). Retaining all qualifying factors with full multiplicity attains the maximum packet size. For constructed quotient Moore codes, the same factorization reduces unique decoding of up to \(\lfloor(n-k)/2\rfloor\) rank errors to parallel or level-by-level Gabidulin decoding in the residue fields.

For consecutive-power evaluations, we derive a systematic successive-difference recurrence valid for any Frobenius step coprime to every residue degree, with unrolled binary XOR depth at most \(n+k-3+d_Q\) (\(k\ge2\), where \(d_Q\) is the output-projection XOR depth). Algebraically, the parity algebra partitions arbitrary quotient-linear MRD codes into field, reduced non-field, and nonreduced classes, characterizing \(\mathbb F_{q^J}\)-linearity, vertical field-linear stacks, and---within the quotient Moore subfamily---generalized Gabidulin equivalence. Conversely, when \(L\) may vary, every fixed systematic \(\mathbb F_{q^J}\)-linear code admits a circular-shift realization. We determine shortest register lengths among degree-\(J\) irreducible moduli and construct an explicit binary sparse-trinomial family at odd packet sizes \(J=3\cdot7^{a-1}\) with length \(7J/3\), \(O(nkJ)\) XOR gates, and depth at most \(n+k-1\).
\end{abstract}
\begin{IEEEkeywords}
Circular shifts, rank-metric codes, systematic encoding, Gabidulin codes.
\end{IEEEkeywords}
\section{Introduction}\label{sec:intro}
A length-\(L\) cyclic register implements multiplication by \(x\) modulo \(x^L-1\) through a circular coordinate shift. Because fixed shifts require only wiring in hardware, circular-shift registers enable low-complexity coding in linear network codes~\cite{Tang2019,Sun2019Odd}, multiplication-preserving root interfaces~\cite[Prop.~3]{Jin2025}, and binary maximum distance separable (MDS) array codes~\cite{Yu2024}. Across these designs, the register length \(L\) is decoupled from the packet dimension.

In rank-metric coding, \(n\) packets of size \(J\) form a \(J\times n\) matrix over \(\mathbb F_q\), and the rank of codeword differences defines the distance~\cite{Delsarte1978,Roth1991}. Ordinary Gabidulin codes attain the rank-metric Singleton bound by evaluating linearized polynomials over \(\mathbb F_{q^J}\)~\cite{Gabidulin1985}, while generalized Gabidulin codes permit any Frobenius step coprime to \(J\)~\cite{Kshevetskiy2005}. Distinct evaluation subspaces can yield inequivalent Gabidulin codes~\cite{SchmidtZhou2018}. Beyond this family, Horlemann-Trautmann and Marshall characterized generalized Gabidulin codes via Frobenius-image intersections~\cite{HorlemannMarshall2017}, and Sheekey constructed non-Gabidulin \(\mathbb F_{q^J}\)-linear maximum rank distance (MRD) codes~\cite{Sheekey2016}.

Realizing rank-metric codes on circular-shift registers raises three basic questions. First, at fixed register length \(L\), what is the largest attainable packet size for given \((n,k)\) and distance \(n-k+1\), and how can the codes be decoded? Second, how can systematic encoding operate directly on the \(k\) message packets without explicit matrix inversion? Third, when packets live in a quotient ring rather than a single field, which \(\mathbb F_{q^J}\)-linear or Gabidulin codes arise---and conversely, can every prescribed \(\mathbb F_{q^J}\)-linear code be realized by circular shifts?

Prior work addressed several special cases. In the cyclotomic setting, Zhai et al.~\cite[Th.~1]{Zhai2026} constructed MRD codes from primitive \(L\)th roots of unity (prime \(q\) coprime to \(L\)), giving packet size \(\varphi(L)\), at most \(\operatorname{ord}_L(q)\) columns, two coefficient-input direct encoders, and partial ordinary Gabidulin criteria~\cite[Th.~3]{Zhai2026}. For prescribed Gabidulin codes, systematic encoding has been studied via normal-basis erasure decoding~\cite[Sec.~V-A]{Silva2009}, fast interpolation~\cite{Puchinger2018}, and Hankel or Toeplitz parity blocks~\cite[Sec.~5]{Neri2020}, while cyclotomic and redundant representations accelerate individual multiplications~\cite{Silverman1999,Wu2002}. Fair hardware comparisons require evaluating complete circuits on identical systematic maps under fixed coordinates.

Our first contribution establishes exact packet-size bounds and decoding. Up to a packet basis change, every identity- and product-preserving \(F\)-linear interface acts through \(A_h=F[x]/(h)\) for a unique monic divisor \(h\mid x^L-1\) of degree \(J\) (with~\cite{Zhai2026} corresponding to \(h=\Phi_L\)). For any prime power \(q\), \(L>1\), and \(1\le k<n\), an \(A_h\)-linear MRD code of \(F\)-dimension \(Jk\) and distance \(n-k+1\) exists if and only if every irreducible factor of \(h\) has degree at least \(n\). Necessity holds for all quotient-closed codes, while consecutive-power Moore evaluation attains the bound for all qualifying moduli, including repeated factors. Retaining all qualifying factors with full multiplicity attains the maximum packet size \(J_{\max}\) (e.g., \(72\) versus \(48\) bits at \(q=2,L=105,n=12\)). For constructed quotient Moore codes, the same factorization reduces unique decoding of up to \(\lfloor(n-k)/2\rfloor\) rank errors to parallel or level-by-level residue-field Gabidulin decoding.

Our second contribution provides direct systematic encoding from the message packets. On consecutive powers of \(z=x\bmod h\), a unique invertible input map places the messages in the first \(k\) columns. Bypassing explicit inversion, we derive a successive-difference recurrence valid for any Frobenius step coprime to every residue degree. Each parity packet requires \(k\) fixed shifts, \(k-1\) additions, and one projection \(Q\), with unrolled binary XOR depth at most \(n+k-3+d_Q\) for \(k\ge2\). Its XOR bound beats both published coefficient-input schedules~\cite{Zhai2026} in the binary odd-prime regime whenever \(k/n\ge1/2\). On identical systematic maps, it reduces XOR gates by \(6.9\%\)--\(70.8\%\) over \(S\)-transform direct encoders on small benchmarks while global greedy pair sharing uses \(2.74\)--\(6.30\) times as many gates on three larger-packet benchmarks (\(J=90,142,240\)).

Our third contribution characterizes the algebraic reach in both directions. Forward, the parity algebra partitions arbitrary quotient-linear MRD codes into field, reduced non-field, and nonreduced classes, characterizing \(\mathbb F_{q^J}\)-linear representations and vertical stacks of independent field-linear MRD codes (squarefree \(h\) on consecutive powers). Within the quotient Moore subfamily of any admissible step \(s\), fieldness further characterizes generalized Gabidulin equivalence (ordinary at \(s=1\)). Insisting on \(\mathbb F_{q^J}\)-linearity at fixed \(L\) can strictly reduce packet size (e.g., \(132\) versus \(142\) bits at \(q=2,L=143,n=10\)). Conversely, when \(L\) may vary, every fixed systematic \(\mathbb F_{q^J}\)-linear code---including prescribed ordinary, generalized, and \(\mathbb F_{q^J}\)-linear twisted Gabidulin codes---admits a circular-shift realization. We determine shortest register lengths among degree-\(J\) irreducible moduli and construct a binary sparse-trinomial family at odd sizes \(J=3\cdot7^{a-1}\) (inaccessible to single-register primitive-root encoders) with length \(7J/3<\frac{7}{6}L_{\min}(2,J)\), \(O(nkJ)\) XOR gates, and depth at most \(n+k-1\).

Section~\ref{sec:model} develops the quotient model, packet-size bounds, and decoder. Section~\ref{sec:systematic} presents the systematic recurrence, depth bound, and benchmarks. Section~\ref{sec:gab} establishes the algebraic classification, shortest lengths, and field-linear benchmarks. Section~\ref{sec:conclusion} concludes.

\section{The circular-shift construction and its parameter bounds}\label{sec:model}
\subsection{Encoding in a length-\texorpdfstring{\(L\)}{L} register}
Let \(F=\F_q\), where \(q=p^b\) for a prime \(p\) and integer \(b\ge 1\). A message consists of \(k\) packets \(\mathbf m_0,\ldots,\mathbf m_{k-1}\in F^J\), and the encoder outputs \(n>k\) packets arranged as the columns of a matrix \(C\in F^{J\times n}\). As in maximum-rank array codes~\cite{Roth1991}, the rank distance between two codewords is the rank of their difference over \(F\). For \(J\ge n\), an \(F\)-linear code of dimension \(Jk\) attains the rank-metric Singleton bound precisely when its minimum rank distance equals \(n-k+1\)~\cite{Delsarte1978,Gabidulin1985}.

In a cyclic register of length \(L>1\), a single circular shift corresponds to multiplication by \(x\) modulo \(x^L-1\). To embed packets of size \(J\) into this register, we choose a nonconstant monic divisor \(h\mid x^L-1\) and define
\[
 \begin{aligned}
 R_L&=F[x]/(x^L-1),& A_h&=F[x]/(h),\\
 J&=\deg h,& z&=x\bmod h .
 \end{aligned}
\]
While rank-metric codes over finite principal ideal rings often measure rank via the minimum number of generators of a column module~\cite{Kamche2019}, here we define the rank weight of a codeword as the ordinary rank over \(F\) of the \(J\times n\) matrix obtained by expanding each ring element as a column vector over \(F\), with \(A_h\) supplying only the internal packet arithmetic.

Write \(\bar m_j=\sum_{u=0}^{J-1}m_j^u z^u\in A_h\) for the polynomial representation of the coefficient vector \(\mathbf m_j=(m_j^0,\ldots,m_j^{J-1})^T\in F^J\). The loading matrix \(P=[I_J\;\;0]^T\in F^{L\times J}\) zero-pads \(\mathbf m_j\) into the first \(J\) positions of the register. Let \(C_L\in F^{L\times L}\) denote the cyclic shift permutation satisfying \(C_L\mathbf e_u=\mathbf e_{(u+1)\bmod L}\), where \(\mathbf e_u\) is the \(u\)th standard basis vector. To read a packet out of the register, we apply the \(J\times L\) reduction matrix \(Q\) whose \(u\)th column is the coefficient vector of \(x^u\bmod h\); in particular, \(QP=I_J\).

\begin{proposition}\label{prop:interface}
For every integer \(e\ge0\), the matrix \(T_e=QC_L^eP\) represents multiplication by \(z^e\) in the polynomial basis \(1,z,\ldots,z^{J-1}\) of \(A_h\). In particular, \(T_e T_v=T_{e+v}\) for all \(e,v\ge0\).
\end{proposition}
\begin{proof}
If a packet represents a polynomial \(a(x)\) of degree less than \(J\), then shifting the zero-padded register \(e\) times produces \(r(x)=x^ea(x)\bmod(x^L-1)\). Since \(h\mid x^L-1\), the difference \(x^ea(x)-r(x)\) is divisible by \(h\), so reading \(r(x)\) via \(Q\) yields \(z^ea(z)\). Applying \(T_v\) followed by \(T_e\) therefore multiplies successively by \(z^v\) and \(z^e\), giving \(T_eT_v=T_{e+v}\).
\end{proof}

To encode \(k\) input packets, we evaluate the linearized polynomial \(b_M(Y)=\sum_{j=0}^{k-1}\bar m_jY^{q^j}\) at the consecutive powers \(1,z,\ldots,z^{n-1}\). By Proposition~\ref{prop:interface}, the \(i\)th output packet (\(0\le i<n\)) takes the algebraic and register forms
\begin{equation}\label{eq:send}
\begin{aligned}
 \bar c_i &= b_M(z^i)=\sum_{j=0}^{k-1}\bar m_j z^{i q^j},\\
 \mathbf c_i &= Q\sum_{j=0}^{k-1} C_L^{i q^j}P\mathbf m_j .
\end{aligned}
\end{equation}
Because \(Q\) is \(F\)-linear, the encoder shifts and accumulates the \(k\) padded packets directly inside \(R_L\) and performs only a single reduction \(Q\) per output column. Figure~\ref{fig:pq-register} illustrates the term \(QC_LP\mathbf m_0\) contributed by the first input packet to the second output column \(\mathbf c_1\) in~\eqref{eq:send}.
\begin{figure*}[t]
\centering
\input{data/figures/pq_matrices}
\caption{Contribution \(QC_{15}P\mathbf m_0\) of the first input packet to \(\mathbf c_1\). Each \(\mathbf m_0\) uses all \(J=\deg h\) independent bit positions allowed by its modulus, eight on the left and twelve on the right. The dividing lines in \(P\), the register vectors, and \(Q\) separate these positions from those initially padded with zeros. The bold \(1\) crosses the boundary on shifting and selects the underlined column of \(Q\). Position zero holds the constant coefficient.}\label{fig:pq-register}
\end{figure*}

To characterize packet-size limits across the general circular-shift framework, we now fix \(q,L,n,k\) and allow arbitrary \(F\)-linear maps \(P:F^J\to R_L\) and \(Q:R_L\to F^J\). For any polynomial \(a=\sum_{e=0}^{L-1}a_e x^e\in R_L\), write \(a(C_L)=\sum_{e=0}^{L-1}a_e C_L^e\) and set \(T(a)=Qa(C_L)P\) (so \(T(x^e)=T_e\)); we require the interface to preserve the identity and products:
\[
 QP=I_J,\qquad T(ab)=T(a)T(b)\quad\text{for all }a,b\in R_L.
\]
Both base-field matrix interfaces in Jin et al.~\cite[Prop.~3, (23)--(24)]{Jin2025} satisfy these identities, as does any pair in which \(P\) maps onto a shift-invariant subspace and \(Q\) restricts to its inverse thereon. With the register length \(L\) and shift permutation \(C_L\) fixed, our goal is to determine the largest packet size \(J\) admitting an \(F\)-linear code of dimension \(Jk\) and minimum rank distance \(n-k+1\) that is closed under applying \(T(a)\) simultaneously to all columns for every \(a\in R_L\).

\begin{lemma}\label{lem:packet-module}
Under the interface identities above, the packet space equipped with the action \(T\) is isomorphic as an \(R_L\)-module to \(A_h\) for a unique monic divisor \(h\mid x^L-1\) of degree \(J\). Conversely, every such divisor arises from a valid interface.
\end{lemma}
\begin{proof}
Let \(W\) be the ideal of \(R_L\) generated by \(P(F^J)\). For any \(w=\sum_i b_i P v_i\in W\) and \(a\in R_L\), the multiplicativity identity gives
\[
 Q(aw)=\sum_i T(ab_i)v_i=T(a)Qw .
\]
Because \(QP=I_J\), the restriction of \(Q\) to \(W\) is surjective. Since \(R_L=F[x]/(x^L-1)\) is a principal ideal ring, \(W\) is generated by a single element, whose image under \(Q\) generates the packet space as a cyclic \(F[x]\)-module. Its annihilator in \(F[x]\) is therefore generated by a unique monic polynomial \(h\mid x^L-1\), yielding an \(R_L\)-module isomorphism with \(F[x]/(h)\) and hence \(\deg h=J\). Conversely, Proposition~\ref{prop:interface} realizes multiplication in \(A_h\) for every monic \(h\mid x^L-1\). Applying the same packet basis change across all columns preserves the rank of every codeword.
\end{proof}

The packet-size bound below assumes both the interface product identity and code closure under every \(T(a)\). For example, take \(F=\mathbb F_2\), \(L=4\), \(P(a,b)=(a,b,0,0)^T\), and \(Qv=(v_0+v_2,v_1+v_2)^T\). Then \(QP=I_2\) and \(T_1(a,b)^T=(b,a+b)^T\), so \([\mathbf m,\,T_1\mathbf m]\) forms a two-bit MRD code with \(n=2,k=1,d=2\). Yet \(T_1^4=T_1\ne I_2=QC_4^4P\) violates the product identity, and \(T_2(a,b)^T=(a,a)^T\) maps the codeword \([(1,0)^T,(0,1)^T]\) outside the code. Under our framework, \(x^4-1=(x+1)^4\) has only a degree-\(1\) factor, so no positive packet size exists.

Throughout the paper, we distinguish three linearity levels: all codes are \(F\)-linear, and interface closure makes them \(A_h\)-linear (Sections~\ref{sec:model}--\ref{sec:systematic} do not assume \(\mathbb F_{q^J}\)-linearity). When \(h\) is reducible, \(A_h\) has zero divisors and differs from \(K=\mathbb F_{q^J}\). Section~\ref{sec:gab} characterizes when a quotient-linear MRD code admits a \(K\)-linear representation and, within the quotient Moore subfamily, when it is equivalent to a generalized or ordinary Gabidulin code.

\subsection{Parameters and evaluation points}
Extending the root-component viewpoint~\cite{Sun2019Odd} beyond the cyclotomic special case \(h=\Phi_L\)~\cite{Zhai2026}, allowing an arbitrary divisor \(h\mid x^L-1\) selects which irreducible factors contribute packet coordinates while keeping \(C_L\) unchanged. Factor \(h\) into powers of distinct monic irreducible polynomials over \(F\):
\[
 h=\prod_{r=1}^{R}g_r^{e_r},\qquad
 K_r=F[x]/(g_r),\qquad \rho_h=\min_{1\le r\le R}\deg g_r .
\]
Table~\ref{tab:parameters} summarizes the resulting parameters under consecutive-power evaluation: the total degree \(\deg h\) governs the packet size, whereas the minimum irreducible factor degree \(\rho_h\) bounds the number of output columns; when \(q\) is prime and \(\gcd(q,L)=1\), specializing \(h=\Phi_L\) gives \(\deg h=\varphi(L)\) and \(\rho_h=\ord_L(q)\), recovering the left column as a special case.

\begin{table}[t]
\centering\footnotesize
\caption{Parameters of one register with consecutive-power evaluation}\label{tab:parameters}
\begin{tabular}{@{}lll@{}}\toprule
Quantity & Primitive roots \cite{Zhai2026} & Divisor \(h\)\\\midrule
Base field & \(\F_q,\ q\) prime & \(\F_q,\ q=p^b\)\\
Register length & \(L>1,\ \gcd(q,L)=1\) & \(L>1\)\\
Packet modulus & \(\Phi_L\) & \(h\mid x^L-1\)\\
Packet size & \(\varphi(L)\) & \(\deg h\)\\
Output count & \(k<n\le\ord_L(q)\) & \(k<n\le\rho_h\)\\
Rank distance & \(n-k+1\) & \(n-k+1\)\\\bottomrule
\end{tabular}
\end{table}

Figure~\ref{fig:pq-register} illustrates this gain at \(q=2,L=15,n=4\). Replacing \(h=\Phi_{15}\) (\(J=8\)) with \(h=\Phi_{15}\Phi_5\) (\(J_{\max}=12\) by Corollary~\ref{cor:max-packet}) raises utilization from \(8/15\) to \(12/15\) under the same shift \(C_{15}\). The first \(J\) columns of \(Q\) form \(I_J\), and the remaining columns store \(x^t\bmod h\) (\(J\le t<15\)). The wider modulus also simplifies \(Q\): independent rowwise evaluation drops from \(28\) two-input XOR gates (row weights \(4\)--\(6\)) on the left to \(12\) gates (uniform row weight \(2\)) on the right.

More generally, the polynomial \(b_M\) may be evaluated at any prescribed tuple \(f=(f_0,\ldots,f_{n-1})\in A_h^n\). We call \(f\) \emph{admissible} if, for every \(r\), the residues \(f_0\bmod g_r,\ldots,f_{n-1}\bmod g_r\) are linearly independent over \(F\) in \(K_r\). When specialized to powers evaluated at primitive roots, this coincides with the independence criterion in~\cite[p.~2866, Th.~1, (33)--(34)]{Zhai2026}. The associated Moore code \(\C_k(A_h,f)\) is the \(A_h\)-row span of \(G=(f_i^{q^j})_{0\le j<k,\,0\le i<n}\). In~\eqref{eq:send}, where \(f_i=z^i\), any nontrivial \(F\)-linear relation among the residues modulo \(g_r\) would produce a nonzero polynomial of degree less than \(n\) divisible by \(g_r\); hence consecutive powers are automatically admissible whenever \(n\le \rho_h\).

\subsection{Sufficiency of the factor-degree condition}\label{sec:bounds}
The minimum irreducible factor degree \(\rho_h\) completely characterizes the existence of \(A_h\)-linear MRD codes.

\begin{theorem}\label{thm:boundary}
Fix \(h\mid x^L-1\), \(J=\deg h>0\), and \(1\le k<n\). An \(A_h\)-linear code in \(A_h^n\) of \(F\)-dimension \(Jk\) and minimum rank distance at least \(n-k+1\) exists if and only if \(n\le\rho_h\). Whenever \(n\le\rho_h\), the encoder~\eqref{eq:send} produces an MRD code. Moreover, for any prescribed tuple \(f\in A_h^n\), the Moore code \(\C_k(A_h,f)\) has \(F\)-dimension \(Jk\) and minimum rank distance \(n-k+1\) if and only if \(f\) is admissible.
\end{theorem}

\begin{proof}[Sufficiency]
Let \(f\in A_h^n\) be admissible and consider any nonzero input \(M\). By linearity, it suffices to prove that the output matrix \(C\) has rank at least \(n-k+1\), or equivalently that \(\dim_F\ker C\le k-1\). We proceed in three steps.

\emph{1) An irreducible modulus.} Suppose \(h=g\) is irreducible, so \(K=F[x]/(g)\) is a field. Since \(M\ne 0\), the linearized polynomial \(b_M(Y)\in K[Y]\) is nonzero; because \(\lambda_i^{q^j}=\lambda_i\) for \(\lambda_i\in F\) and \(q^j\)th powering is additive, \(b_M\) defines an \(F\)-linear map on \(K\), so every \(\lambda=(\lambda_i)\in\ker C\) satisfies
\[
 0=\sum_{i=0}^{n-1}\lambda_i b_M(f_i)
   =b_M\!\left(\sum_{i=0}^{n-1}\lambda_i f_i\right).
\]
Because the \(f_i\) are \(F\)-linearly independent, the map \(\lambda\mapsto\sum_i\lambda_i f_i\) embeds \(\ker C\) injectively into the root space of \(b_M\) in \(K\). Hence \(q^{\dim_F\ker C}\le\deg b_M\le q^{k-1}\), giving \(\dim_F\ker C\le k-1\).

\emph{2) A prime-power modulus.} Now let \(h=g^e\) with \(e>1\), and let \(\nu<e\) be the largest integer such that every \(\bar m_j\) lies in \(g^\nu A_h\). Write \(\bar m_j=g^\nu u_j\), where each \(u_j\) is well-defined modulo \(g^{e-\nu}\) and at least one \(u_j\) is nonzero modulo \(g\), and set \(B(Y)=\sum_{j=0}^{k-1} u_jY^{q^j}\). Any \(\lambda\in\ker C\) satisfies
\[
 g^\nu B\!\left(\sum_{i=0}^{n-1}\lambda_i f_i\right)\equiv 0\pmod{g^e},
\]
so \(B(\sum_i\lambda_i f_i)\equiv 0\pmod{g^{e-\nu}}\) and in particular modulo \(g\). Since the reduction of \(B\) modulo \(g\) is a nonzero linearized polynomial over \(F[x]/(g)\) and admissibility makes \(\lambda\mapsto\sum_i\lambda_i(f_i\bmod g)\) injective, step~1 yields \(\dim_F\ker C\le k-1\).

\emph{3) An arbitrary modulus.} By the Chinese remainder theorem, a nonzero input \(M\) has a nonzero image in \((F[x]/(g_r^{e_r}))^k\) for at least one index \(r\). Reducing the entire codeword \(C\) modulo \(g_r^{e_r}\) produces the corresponding evaluation codeword in that component, and every \(F\)-linear column relation on \(C\) survives reduction. Steps~1 and~2 therefore yield \(\dim_F\ker C\le k-1\), so \(\rk(C)\ge n-k+1\).

Consequently, the evaluation map is injective and \(\C_k(A_h,f)\) has \(F\)-dimension \(Jk\). If its minimum rank distance is \(d\), puncturing any \(d-1\) columns remains injective, and the remaining \(n-d+1\) columns span at most \(J(n-d+1)\) coordinates over \(F\); hence \(Jk\le J(n-d+1)\), giving \(d\le n-k+1\) and thus equality. Finally, when \(n\le\rho_h\), the consecutive powers in~\eqref{eq:send} are admissible, establishing existence.
\end{proof}

\subsection{Necessity from the two linearity properties}
The bound \(n\le\rho_h\) holds for every \(A_h\)-linear MRD code, even without a Moore structure, and admissibility is necessary for Moore codes.

\begin{proof}[Necessity]
Let \(\C\subseteq A_h^n\) be an \(A_h\)-linear code of \(F\)-dimension \(Jk\) and minimum rank distance at least \(d_\star=n-k+1\). We establish necessity in two steps, exploiting \(F\)-linearity and \(A_h\)-linearity in turn.

\emph{1) Linearity over \(F\).} Consider any \(F\)-linear \(u\times n\) matrix code of dimension \(uk>0\) and minimum rank distance at least \(d_\star\)~\cite{Delsarte1978}. Since every nonzero matrix has rank at most \(u\), we must have \(u\ge d_\star\). Deleting any \(d_\star-1\) rows is injective, as a codeword supported solely on the deleted rows has rank at most \(d_\star-1\). Comparing \(F\)-dimensions gives
\[
 uk\le n(u-d_\star+1)=n(u-n+k),
 \qquad (n-k)(u-n)\ge0 .
\]
Since \(n>k\), this forces \(n\le u\). Setting \(u=J\) yields \(n\le J\).

\emph{2) Linearity over \(A_h\).} Fix an arbitrary irreducible factor \(g\mid h\) of degree \(m\), and put \(\eta=h/g\). The principal ideal \(I=\eta A_h\) has \(F\)-dimension \(m\), because \([v]_g\mapsto[\eta v]_h\) maps \(F[x]/(g)\) onto \(I\) with kernel determined by \(h\mid\eta v\iff g\mid v\).

Projecting \(\C\) onto its first \(k\) packets is injective, as any codeword vanishing on those \(k\) columns has at most \(n-k\) nonzero columns and hence rank at most \(n-k<d_\star\). Because domain and codomain both have \(F\)-dimension \(Jk\), this projection is an \(A_h\)-linear isomorphism. Let \(\operatorname{Enc}:A_h^k\to\C\) denote its inverse, which is likewise \(A_h\)-linear. Restricting inputs to \(I^k\) yields a subcode
\[
 \operatorname{Enc}(I^k)
 =\operatorname{Enc}(\eta A_h^k)=\eta\C\subseteq I^n
\]
of \(F\)-dimension \(mk\). Expanding its columns in any fixed \(F\)-basis of \(I\) preserves rank and produces an \(F\)-linear \(m\times n\) code of dimension \(mk\) and minimum distance at least \(d_\star\). Applying step~1 yields \(n\le m\) for every irreducible factor \(g\mid h\) (including repeated factors), and taking the minimum over all \(g\mid h\) proves \(n\le\rho_h\).

Finally, to verify necessity of admissibility, assume that the Moore code \(\C_k(A_h,f)\) for a prescribed tuple \(f\in A_h^n\) has \(F\)-dimension \(Jk\) and minimum rank distance \(d_\star=n-k+1\). Suppose to the contrary that the residues \(f_i\bmod g\) modulo some irreducible factor \(g\mid h\) satisfy a nontrivial relation \(\sum_i\lambda_i f_i\equiv 0\pmod g\) with \(0\ne\lambda\in F^n\). Because \(gI=0\), every Moore codeword with coefficients \(\bar m_j\in I\) satisfies
\[
 \sum_{i=0}^{n-1}\lambda_i b_M(f_i)
   =\sum_{j=0}^{k-1}\bar m_j\Bigl(\sum_{i=0}^{n-1}\lambda_i f_i\Bigr)^{q^j}=0 .
\]
Because \(\C_k(A_h,f)\) has \(F\)-dimension \(Jk\), its evaluation map is injective, so these codewords form a subcode of dimension \(mk\) inside \(I^n\). Right-multiplying each codeword by an invertible matrix over \(F\) whose first column is \(\lambda\) preserves rank while zeroing out the first column. By the minimum distance \(d_\star=n-k+1\), deleting any \(n-k\) of the remaining columns is injective, leaving only \(k-1\) potentially nonzero columns in \(I\) and hence dimension at most \(m(k-1)<mk\), a contradiction. Thus \(f\) must be admissible.
\end{proof}

\subsection{Choosing the modulus for maximum packet size}
When \(p\mid L\), \(x^L-1\) has repeated roots, akin to repeated-root cyclic codes under the Hamming metric~\cite{Castagnoli1991}. By Theorem~\ref{thm:boundary}, maximizing \(J=\deg h\) simply retains every irreducible factor of degree at least \(n\) with full multiplicity.

\begin{corollary}\label{cor:max-packet}
Fix \(q=p^b\), \(L=p^a\ell\) with \(p\nmid\ell\), and \(1\le k<n\). Among all interfaces and codes satisfying Lemma~\ref{lem:packet-module} and Theorem~\ref{thm:boundary}, the attainable positive packet sizes are precisely the positive sums \(\sum_g u_g\deg g\), where \(g\) ranges over the monic irreducible factors of \(x^\ell-1\) of degree at least \(n\) and \(0\le u_g\le p^a\) are integers. The maximum packet size (taken to be zero if no such factor exists) is
\begin{equation}\label{eq:jmax}
 J_{\max}(q,L,n)
   =p^a\!\sum_{\substack{t\mid\ell,\ t>1\\ \ord_t(q)\ge n}}\!\varphi(t).
\end{equation}
If \(\ell>1\) and \(k<\ord_\ell(q)\), the largest attainable output count is \(n_{\max}=\ord_\ell(q)\). Furthermore, for fixed \(q,n\) and \(\gcd(q,L)=1\),
\[
 0\le L-J_{\max}(q,L,n)\le \sum_{d=1}^{n-1}(q^d-1),
\]
so that \(J_{\max}(q,L,n)/L\to1\) as the coprime lengths \(L\) tend to infinity.
\end{corollary}
\begin{proof}
Over \(F\) we have \(x^L-1=(x^\ell-1)^{p^a}\), where \(x^\ell-1\) is squarefree because \(p\nmid\ell\). For each divisor \(t>1\) of \(\ell\), the cyclotomic polynomial \(\Phi_t\) has \(\varphi(t)\) roots of multiplicative order \(t\), each of degree \(d=\ord_t(q)\) over \(F\)~\cite[Th.~2.47]{LidlNiederreiter1997} (since the least positive \(d\) with \(\beta^{q^d}=\beta\) is the least \(d\) with \(t\mid q^d-1\)). Thus \(\Phi_t\) contributes \(p^a\varphi(t)\) to the maximal degree precisely when \(d\ge n\), whereas the remaining root \(1\) has degree \(1<n\). Theorem~\ref{thm:boundary} yields the attainable sums and~\eqref{eq:jmax}.

For \(\ell>1\), every \(\ord_t(q)\) with \(1<t\mid\ell\) divides \(\ord_\ell(q)\), and the primitive \(\ell\)th roots attain this maximum, giving \(n_{\max}=\ord_\ell(q)\). When \(\gcd(q,L)=1\), all \(L\) roots are distinct, and every discarded root lies in \(\mathbb F_{q^d}^{\,*}\) for some \(1\le d<n\). Counting the nonzero elements across these \(n-1\) fields yields the stated upper bound on the deficit \(L-J_{\max}(q,L,n)\).
\end{proof}

For \(\ell>1\) and fixed \(n>k\),~\eqref{eq:jmax} immediately implies
\[
 \frac{J_{\max}(q,p^a\ell,n)}{p^a\ell}
   =\frac{J_{\max}(q,\ell,n)}{\ell},
\]
meaning that repeated roots scale the maximum packet size and the register length by the same factor \(p^a\). (When \(\ell=1\), only the linear factor \(x-1\) occurs, so no \(1\le k<n\) is feasible.)

\begin{figure}[t]
\centering
\input{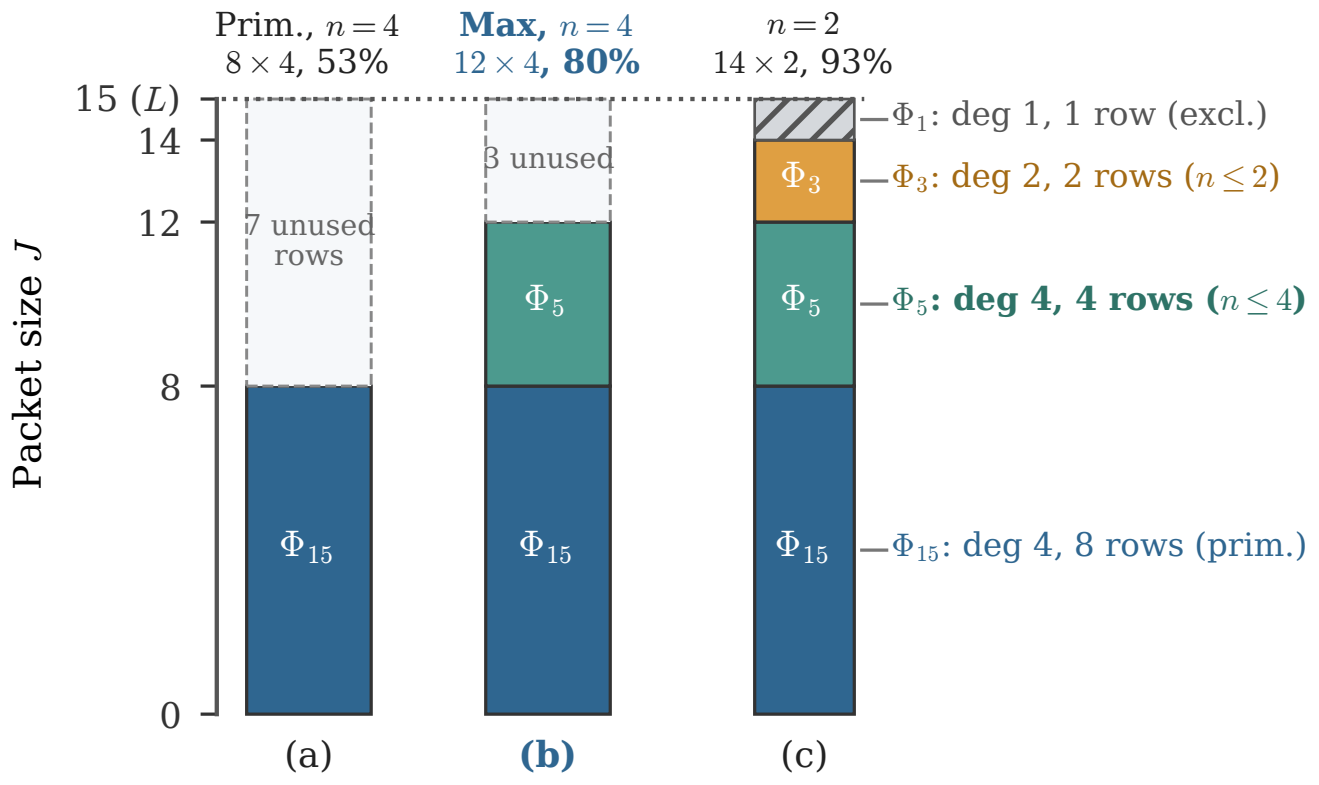}
\caption{Factor-degree threshold and register utilization at \(q=2, L=15\) under \(x^{15}-1=\Phi_{15}\Phi_5\Phi_3\Phi_1\) (shown in a CRT-adapted basis). Solid bands show active packet dimensions, dashed regions mark remaining register capacity up to \(L=15\), and the hatched top row \(\Phi_1\) is always excluded by \(1<n\). Columns show (a) \(h=\Phi_{15}\), (b) \(h=\Phi_{15}\Phi_5\), and (c) \(h=\Phi_{15}\Phi_5\Phi_3\).}\label{fig:shape-layers}
\end{figure}

Figure~\ref{fig:shape-layers} illustrates this threshold at \(q=2, L=15\). Under \(x^{15}-1=\Phi_{15}\Phi_5\Phi_3\Phi_1\), the register splits into four bands of irreducible degrees \(4,4,2,1\) contributing \(8,4,2,1\) rows. At \(n=4\), \(h=\Phi_{15}\) uses \(8\) rows (\(53\%\)), whereas \(h=\Phi_{15}\Phi_5\) reaches \(12\times4\) (\(80\%\)). Lowering to \(n=2\) unlocks \(\Phi_3\) (\(14\times2\), \(93\%\)), while \(\Phi_1\) is always excluded by \(1<n\).

For squarefree \(h\), the Chinese remainder theorem splits the Moore code into a vertical stack of independent residue-field Gabidulin codes with the same \(n\) and \(k\). At \(q=2, L=105\), retaining \(\Phi_{35}\) and \(\Phi_{105}\), whose irreducible factors all have degree \(12\), raises \(J\) from \(48\) to \(72\) bits at \(n=12\). At \(L=210\), taking \(h=(\Phi_{35}\Phi_{105})^2\) attains \(J_{\max}=144\) at the same utilization \(72/105\), though Section~\ref{sec:gab} shows that repeated factors produce algebraically inequivalent codes.

\begin{figure*}[t]
\centering
\input{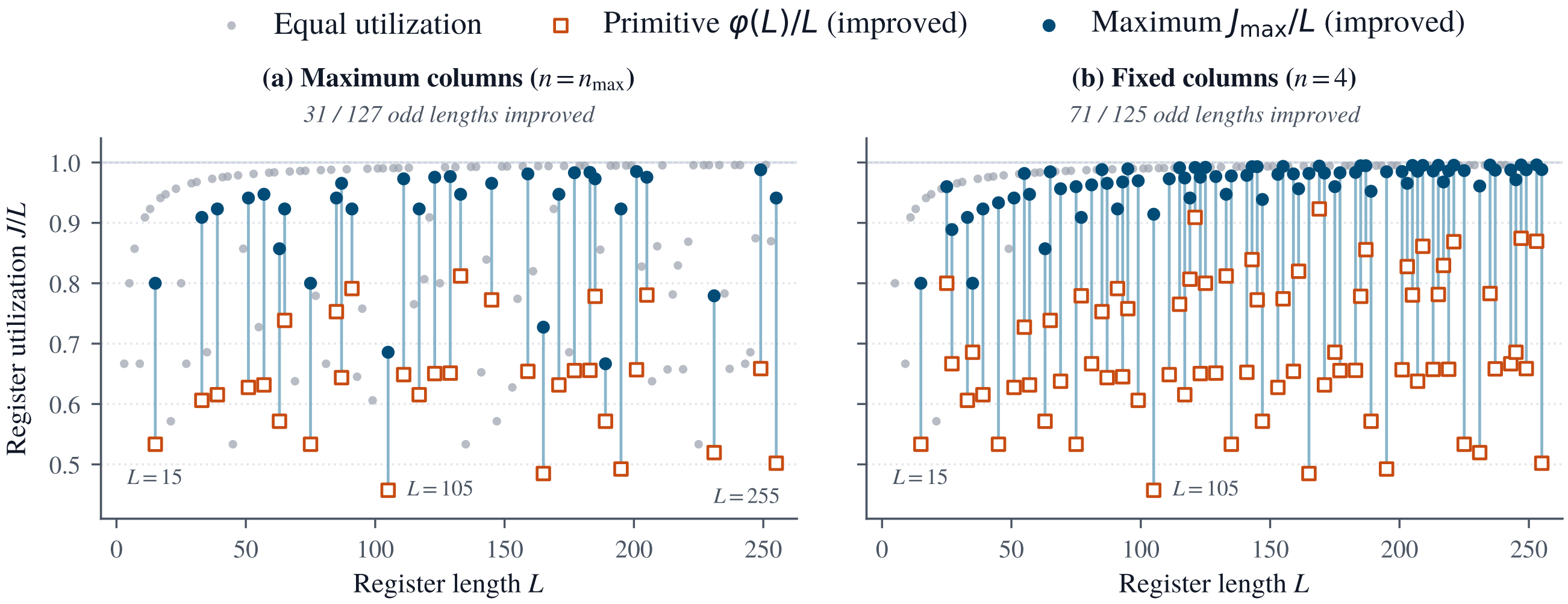}
\caption{Register utilization \(J/L\) of one binary packet across all odd lengths \(3\le L\le255\) at matched \(L,n\): (a) maximum columns \(n=n_{\max}\), and (b) fixed \(n=4\). Gray dots mark lengths with equal utilization; vertical stems connect \(\varphi(L)/L\) (hollow squares) to \(J_{\max}/L\) (solid circles) where choosing \(h\) strictly improves utilization.}\label{fig:utilization}
\end{figure*}

Figure~\ref{fig:utilization} compares \(\varphi(L)/L\) with \(J_{\max}(2,L,n)/L\) across all 127 odd lengths \(3\le L\le255\). Retaining all qualifying factors strictly improves utilization at \(31\) lengths for \(n=n_{\max}\) and at \(71\) of \(125\) feasible lengths for \(n=4\), increasing payload per packet at fixed rate \(k/n\) and rank distance.

\subsection{Unique decoding in the residue fields}\label{sec:residue-decode}
The factorization of \(h\) also yields a bounded-distance unique decoder for the constructed Moore codes up to the full radius \(t=\lfloor(n-k)/2\rfloor\). Let \(G=(f_i^{q^j})_{0\le j<k,\,0\le i<n}\) over \(A_h\) correspond to an admissible tuple \(f\), and let \(Y=aG+E\) with \(\operatorname{rank}_F E\le t\). Applying the same \(F\)-linear map to every packet preserves this rank bound. For squarefree \(h\), reducing \(Y\) modulo each \(g_r\), running a Gabidulin decoder over \(K_r=F[x]/(g_r)\)~\cite{Gabidulin1985}, and applying the Chinese remainder theorem recovers \(a\).

For a prime-power component \(A=F[x]/(g^e)\) (\(m=\deg g\), \(\pi=g\bmod g^e\)), we decode level by level in powers of \(\pi\). Because \(X^{q^m}-X\) has formal derivative \(-1\), Hensel's lemma lifts every root in \(F[x]/(g)\) uniquely to \(A\). Since \(u\mapsto u^{q^m}\) is a ring endomorphism in characteristic \(p\), its fixed set \(K=\{u\in A:u^{q^m}=u\}\) is a coefficient subfield isomorphic to \(F[x]/(g)\). Every \(u\in A\) then has a unique \(\pi\)-adic expansion \(u=\sum_{\ell=0}^{e-1}u_\ell\pi^\ell\) (\(u_\ell\in K\)) with \(F\)-linear projections \(u\mapsto u_\ell\). Expanding \(a,G,Y,E\) in \(\pi\), level \(\ell\) (\(0\le\ell<e\)) satisfies
\begin{equation}\label{eq:decode-level}
 Y_\ell-\sum_{i=0}^{\ell-1}a_iG_{\ell-i}=a_\ell G_0+E_\ell ,
\end{equation}
where \(G_0\) generates the residue Gabidulin code over \(K\) and \(\operatorname{rank}_F E_\ell\le t\). Subtracting lower levels and decoding from \(\ell=0\) to \(e-1\), then recombining across all components, recovers \(a\) in \(\sum_r e_r\) residue-field decoder calls plus at most \(kn\binom{e_r}{2}\) multiply-adds in \(K_r\) per component.

The same method extends to any Frobenius step \(s\ge1\) coprime to every \(m_r=\deg g_r\) (Section~\ref{sec:systematic}). Since \(K\) is stable under \(u\mapsto u^{q^s}\), \(G_0\) in~\eqref{eq:decode-level} is a valid step-\(s\) generalized Gabidulin generator, so calling a generalized Gabidulin decoder over each \(K_r\) recovers \(a\) up to radius \(t\). On any received word \(Y\), residue-decoder failures propagate; after recombination, the decoder forms \(\widehat C=\widehat aG\) and accepts only if \(\operatorname{rank}_F(Y-\widehat C)\le t\). For Algorithm~\ref{alg:rec}, the decoded systematic message consists of the first \(k\) packets of \(\widehat C\).

\section{Systematic encoding from the message packets}\label{sec:systematic}
\subsection{An invertible change of input}
In~\eqref{eq:send}, input packets act as polynomial coefficients, so the first \(k\) outputs generally differ from the message \(M=(\mathbf m_0,\ldots,\mathbf m_{k-1})\in F^{J\times k}\). We seek coefficients \(A=(\mathbf a_0,\ldots,\mathbf a_{k-1})\) whose evaluation begins with \(M\). Let \(M'\) and \(A'\) stack the columns of \(M\) and \(A\) into length-\(Jk\) vectors. More generally, we evaluate \(b_{A,s}(Y)=\sum_{j=0}^{k-1}\bar a_j Y^{q^{sj}}\) for any step \(s\ge 1\), recovering~\eqref{eq:send} at \(s=1\).

\begin{theorem}[Systematic input transformation]\label{prop:systematic}
Let \(1\le k<n\le\rho_h\) and assume \(\gcd(s,\deg g)=1\) for every irreducible factor \(g\mid h\). Evaluating \(b_{A,s}\) on any admissible tuple yields an \(A_h\)-linear MRD code of \(F\)-dimension \(Jk\) and minimum rank distance \(n-k+1\). On the consecutive powers \(1,z,\ldots,z^{n-1}\), there exists a unique invertible transformation \(A'=SM'\) producing \(\mathbf c_i=\mathbf m_i\) for all \(0\le i<k\) and every message \(M\). In terms of \(T_e=QC_L^eP\), this transformation is given by
\[
 E=(T_{i q^{sj}})_{0\le i,j<k},\qquad S=E^{-1},
\]
where block row \(i\) indexes the output packet and block column \(j\) indexes the input coefficient (both zero-indexed). Moreover, the resulting systematic encoder generates the exact same MRD code.
\end{theorem}
\begin{proof}
For each irreducible factor \(g\mid h\) of degree \(m\), the condition \(\gcd(s,m)=1\) gives \([K_g\cdot\mathbb F_{q^s}:\mathbb F_{q^s}]=m=[K_g:F]\), so any \(F\)-basis of \(K_g=F[x]/(g)\) remains an \(\mathbb F_{q^s}\)-basis of the compositum \(K_g\cdot\mathbb F_{q^s}\) (i.e., \(K_g\) and \(\mathbb F_{q^s}\) are linearly disjoint over \(F\)). Consequently, any \(F\)-linearly independent subset of \(K_g\) remains \(\mathbb F_{q^s}\)-linearly independent in \(K_g\cdot\mathbb F_{q^s}\). Because a nonzero \(q^s\)-linearized polynomial \(\sum_{j=0}^{k-1}a_jY^{q^{sj}}\) over \(K_g\) has degree at most \(q^{s(k-1)}\), its root space in the compositum has \(\mathbb F_{q^s}\)-dimension at most \(k-1\), so its kernel in \(K_g\) has \(F\)-dimension at most \(k-1\) (the field bound for generalized Gabidulin codes~\cite{Kshevetskiy2005}). For any nonzero input \(A\), select a prime-power component modulo \(g^e\) in which \(A\) has a nonzero image and factor out the highest common power of \(g\) from its coefficients. As in the proof of Theorem~\ref{thm:boundary}, admissibility embeds the space of \(F\)-linear column relations into the kernel of the resulting nonzero polynomial over \(K_g\), forcing output rank at least \(n-k+1\). Injectivity and the Singleton bound yield the stated dimension and distance.

On consecutive powers, the vector \(EA'\) stacks the first \(k\) output packets. If \(EA'=0\), then at most \(n-k\) output columns are nonzero, so the rank bound forces \(A'=0\). Hence \(E\) is nonsingular, \(S=E^{-1}\) is uniquely determined by \(ES=I\), and bijectivity of \(S\) preserves the code.
\end{proof}

Theorem~\ref{prop:systematic} shows that the first \(k\) packets uniquely determine the codeword. The same rank argument gives \(S=E^{-1}\) with \(E_{ij}=M_{f_i^{q^{sj}}}\) for any admissible tuple \(f\) (where \(M_b\) is multiplication by \(b\) on \(A_h\)). Every \(A_h\)-linear MRD code admits a systematic generator \([I_k\mid B]\) over \(A_h\); more generally, every fixed systematic \(A_h\)-linear map is realizable by \(F\)-linear combinations of circular shifts via \(b_{jt}=p_{jt}(z)\). On consecutive powers, we next bypass explicit parity-matrix synthesis altogether.

\subsection{Recursion for the remaining packets}
Set \(t_j=z^{q^{sj}}\) in \(A_h\) (\(0\le j<k\)), so \(\bar c_i=\sum_{j=0}^{k-1}\bar a_j t_j^i\). At \(k=2\), one shifted difference eliminates \(\bar a_0\),
\[
 \bar c_i-t_0\bar c_{i-1}=\bar a_1(t_1-t_0)t_1^{i-1},
\]
advancing purely by \(t_1\). For general \(k\), progressive elimination mirrors Bj\"orck and Pereyra~\cite[eq.~(17)]{BjorckPereyra1970}, and with \(e_j=q^{sj}\bmod L\), each shift \(C_L^{e_j}\) multiplies by \(t_j\) (Proposition~\ref{prop:interface}).

\begin{proposition}[Recursion on consecutive evaluations]\label{prop:recurrence}
Given the first \(k\) packets of Theorem~\ref{prop:systematic}, Algorithm~\ref{alg:rec} generates the remaining \(n-k\) parity packets in order. Initialization requires \(\binom{k}{2}\) fixed register shifts and \(\binom{k}{2}\) vector subtractions, while each parity packet requires \(k\) fixed shifts, \(k-1\) vector additions, and one projection \(Q\). The working storage is \(O(kL)\) symbols of \(F\).
\end{proposition}
\begin{proof}
For column index \(i\) and difference order \(r\le i\), define
\begin{equation}\label{eq:difference}
 d_i^{(0)}=\bar c_i,\qquad
 d_i^{(r+1)}=d_i^{(r)}-t_r d_{i-1}^{(r)}
 \quad (i>r).
\end{equation}
Induction on \(r\) yields
\[
 d_i^{(r)}=\sum_{j=r}^{k-1}\bar a_j t_j^{\,i-r}
                      \prod_{v=0}^{r-1}(t_j-t_v),
\]
because subtracting \(t_r\) times the preceding column multiplies the \(j\)th term by \(t_j-t_r\) and annihilates the term \(j=r\). In particular, \(d_i^{(k)}=0\) for all \(i\ge k\). Note that this identity relies solely on ring addition and multiplication in \(A_h\), and hence remains valid even when \(h\) has repeated factors.

Initializing with \(d_i^{(0)}=\bar m_i\) for \(0\le i<k\), forming successive differences produces rows of lengths \(k-1,k-2,\ldots,1\), whose final entries all lie in column \(k-1\). Once the \(k\) saved entries \(d_{i-1}^{(0)},\ldots,d_{i-1}^{(k-1)}\) are available for column \(i-1\), setting \(d_i^{(k)}=0\) and running the backward update
\[
 d_i^{(r)}=t_r d_{i-1}^{(r)}+d_i^{(r+1)}
                 \qquad (r=k-1,\ldots,0)
\]
computes each entry from the next higher difference just obtained in column \(i\), concluding with \(d_i^{(0)}=\bar c_i\). Inducting over \(i=k,\ldots,n-1\) generates all parity packets in order.

To execute the recurrence in the length-\(L\) register, we maintain a representative of each difference in \(R_L\). Because \(h\mid x^L-1\), shifting a representative by \(e_r\) positions multiplies its residue modulo \(h\) by \(t_r\), allowing all subtractions and additions to be performed inside \(R_L\) before applying the projection \(Q\) once at each parity output. The initialization triangle comprises \(\binom{k}{2}\) differences, and each subsequent parity column shifts all \(k\) saved states and performs \(k-1\) additions (since \(d_i^{(k)}=0\)). Two temporary rows of at most \(k\) register vectors alongside the \(k\) saved states occupy \(O(kL)\) symbols of storage. When \(k=1\), initialization is empty and each parity packet requires only one shift and one projection.
\end{proof}

\begin{algorithm}[t]
\caption{Systematic encoding by successive differences}\label{alg:rec}
\begin{algorithmic}[1]
\Require Packets \(\mathbf m_0,\ldots,\mathbf m_{k-1}\), \(n,P,Q,C_L\), fixed shifts \(e_r=q^{sr}\bmod L\) for \(0\le r<k\)
\State Output \(\mathbf m_0,\ldots,\mathbf m_{k-1}\) in order
\State \(u_j\gets P\mathbf m_j\) for \(0\le j<k\)
\State \(s_0\gets u_{k-1}\)
\For{\(r=0,\ldots,k-2\)}
  \For{\(j=r+1,\ldots,k-1\)}
     \State \(v_j\gets u_j-C_L^{e_r}u_{j-1}\)
  \EndFor
  \State \(s_{r+1}\gets v_{k-1}\), \(\ u\gets v\)
\EndFor
\For{\(i=k,\ldots,n-1\)}
  \State \(s_{k-1}\gets C_L^{e_{k-1}}s_{k-1}\)
  \For{\(r=k-2,\ldots,0\) in descending order}
     \State \(s_r\gets C_L^{e_r}s_r+s_{r+1}\)
  \EndFor
  \State Output \(Qs_0\)
\EndFor
\end{algorithmic}
\end{algorithm}

\begin{example}[Generating two parity packets]\label{ex:recurrence}
Take \(q=2\), \(L=5\), \(h=\Phi_5\), \(s=1\), \((n,k)=(4,2)\), and message \((\bar m_0,\bar m_1)=(1,1+z)\). Here \(t_0=z\) and \(t_1=z^2\), giving the initial saved column \(d_1^{(0)}=1+z\) and \(d_1^{(1)}=(1+z)-z=1\). The two parity updates are
\[
\begin{array}{c|cc}
 i & d_i^{(1)}=z^2 d_{i-1}^{(1)}
   & d_i^{(0)}=z d_{i-1}^{(0)}+d_i^{(1)}\\ \hline
 2 & z^2 & z(1+z)+z^2=z\\
 3 & z^4 & z^2+z^4=1+z+z^3 ,
\end{array}
\]
where the final reduction uses \(h=x^4+x^3+x^2+x+1\). The third packet \(z\) feeds directly into the update for the fourth, yielding the systematic codeword \((1,\,1+z,\,z,\,1+z+z^3)\).
\end{example}

Over \(\mathbb F_2\), assume fixed shifts and copies are wired, and let \(\gamma_h\) be the two-input XOR cost of \(Q\). By Proposition~\ref{prop:recurrence}, the total XOR count satisfies
\begin{equation}\label{eq:xorschedule}
 C_{\mathrm{sys}}\le
 L\left[\binom{k}{2}+(n-k)(k-1)\right]+(n-k)\gamma_h .
\end{equation}

\begin{proposition}[Combinational depth of Algorithm~\ref{alg:rec}]\label{prop:depth}
Under binary fixed shift wiring (or, over a general base field \(\mathbb F_q\), counting layers of base-field additions and subtractions), let \(d_Q\) denote the XOR depth of the full output projection \(Q\) for any qualifying modulus and Frobenius step. Then the unrolled combinational XOR depth of Algorithm~\ref{alg:rec} is at most \(n+k-3+d_Q\) for \(k\ge2\), and at most \(d_Q\) for \(k=1\).
\end{proposition}
\begin{proof}
For \(k=1\), each parity packet is formed by one wired shift and one projection, giving depth at most \(d_Q\) (and potentially strictly less when zero-padded inputs simplify \(Q\)). For \(k\ge2\), let \(D_{t,r}\) denote the depth of state \(s_r\) after parity update \(t\), with \(t=0\) after initialization. The difference triangle gives \(D_{0,r}\le r\), while \(s_{k-1}\) is subsequently only wired-shifted so \(D_{t,k-1}\le k-1\). Each lower state satisfies
\[
 D_{t,r}\le 1+\max\{D_{t-1,r},D_{t,r+1}\}.
\]
Inducting on \(t\ge1\) and descending from \(r=k-2\) to \(0\) at each step yields \(D_{t,r}\le 2k-3-r+t\) for all \(0\le r\le k-2\); setting \(t=n-k\), \(r=0\) and appending \(Q\) gives \(n+k-3+d_Q\).
\end{proof}

\subsection{Comparison with the two direct encoders}\label{sec:directcomparison}
We compare Algorithm~\ref{alg:rec} with the two direct encoders of~\cite{Zhai2026} on their common binary regime: odd prime \(L\), \(h=\Phi_L\), \(J=L-1\), and \(2\le k<n\le\ord_L(2)\) at \(1,z,\ldots,z^{n-1}\). Set \(D=P^T=[I_J\ 0]\) and \(\tau(x)=(x^L-1)/h=1+x\). With \(G_L=[I_J\ 0]\)~\cite[pp.~2867--2868, (47), (50)]{Zhai2026}, Methods~1 and~2 map coefficient \(j\) to output \(i\) via
\[
 T^{(1)}_e=QC_L^eP,\qquad
 T^{(2)}_e=DC_L^e\tau(C_L)P,\qquad e=i2^j .
\]
Method~1 sums shifted inputs in \(R_L\) and projects via \(Q\); Method~2 preprocesses by \(\tau(C_L)P\) and sums \(J\) coordinates. Since \(\tau(bh+r)\equiv\tau r\pmod{x^L-1}\) for \(\deg r<J\), the invertible bidiagonal matrix \(W=D\tau(C_L)P\) satisfies \(T^{(2)}_e=WT^{(1)}_e\): Method~2 simply applies \(W\) to each packet of Method~1.

\begin{proposition}[Comparison at rates of at least one half]\label{prop:directcost}
Under fixed shift wiring, let \(U\) be the XOR upper bound~\eqref{eq:xorschedule} for Algorithm~\ref{alg:rec} on \(k\) systematic input packets, and let \(N_1,N_2\) be the published XOR counts for the two coefficient-input schedules across all \(n\) outputs. In the common regime above, \(k/n\ge1/2\) implies \(U<\min\{N_1,N_2\}\).
\end{proposition}
\begin{proof}
Because \(z^{L-1}=\sum_{i=0}^{L-2}z^i\), the reduction \(Q=[I_J\ \mathbf1]\) costs \(\gamma_h=L-1\) XOR gates. Method~1 uses \((k-1)L\) bit additions plus one reduction at each of the \(n\) outputs, while Method~2 incurs \(kL\) XORs for preprocessing and \((k-1)(L-1)\) XORs per output~\cite[p.~2874, (106)--(109)]{Zhai2026}. Comparing these totals against~\eqref{eq:xorschedule} gives
\[
 \begin{aligned}
 N_1&=n(kL-1),\\
 N_2&=kL+n(k-1)(L-1),\\
 U&=L\binom{k}{2}+(n-k)(kL-1).
 \end{aligned}
\]
Immediately, \(N_1-U=k\bigl((k+1)L/2-1\bigr)>0\). For Method~2, expanding the difference yields
\[
 N_2-U=\bigl(k(k+3)/2-n\bigr)L-n(k-2)-k,
\]
which decreases monotonically with \(n\). Whenever \(n\le 2k\), this difference is bounded below by its value at \(n=2k\), namely \(k\bigl((k-1)(L-4)/2+1\bigr)>0\), where \(L\ge5\) follows from \(2\le k<n\le\ord_L(2)\).
\end{proof}

For a single parity packet (\(n=k+1\)), \(U=Lk(k+1)/2-1\), so \(U/N_2\to 1/2\) as \(k\) grows.

Table~\ref{tab:directcircuits} separates coefficient input from systematic input. All five systematic circuits compute the identical polynomial-basis map. The \(S\)-transform direct encoders copy the message, multiply by offline-precomputed \(S=E^{-1}\), and evaluate only the \(n-k\) parity columns (Direct~2 appends prefix XOR \(W^{-1}\)). All multi-input sums in the direct, rowwise, and global Paar pair-sharing~\cite{Paar1997} circuits use depth-balanced XOR trees (Appendix~\ref{app:validation}).

\begin{table}[t]
\centering\footnotesize
\caption{XOR gate count and depth (gates/depth) on four small-packet binary benchmarks (\(h=\Phi_L\), \(J=L-1\le12\)). Bold marks the smallest gate count among the systematic circular-shift encoders.}\label{tab:directcircuits}
\setlength{\tabcolsep}{1.8pt}
\begin{tabular}{@{}lrrrr@{}}
\toprule
\((L,n,k)\)&\((5,4,3)\)&\((11,10,2)\)&\((11,10,9)\)&\((13,12,9)\)\\
Packet size \(J\)&\(4\)&\(10\)&\(10\)&\(12\)\\
\midrule
\multicolumn{5}{@{}l}{\emph{Non-systematic prior encoders~\cite{Zhai2026} (coeff.\ input, native basis)}}\\
Direct 1&41/3&181/2&881/5&1273/5\\
Direct 2&41/3&118/2&881/5&1251/5\\
\midrule
\multicolumn{5}{@{}l}{\emph{Systematic circular-shift encoders (identical systematic map)}}\\
\(S\)-transform + Direct 1~\cite{Zhai2026}&46/6&189/8&1563/11&2391/12\\
\(S\)-transform + Direct 2~\cite{Zhai2026}&52/9&207/17&1635/20&2490/23\\
Recurrence (Alg.~\ref{alg:rec})&\textbf{24}/5&\textbf{176}/10&\textbf{477}/17&\textbf{799}/19\\
\midrule
\multicolumn{5}{@{}l}{\emph{Unstructured binary baselines (same map, small \(J\le12\))}}\\
Rowwise&22/4&647/5&365/6&1844/6\\
Pair-sharing~\cite{Paar1997}&14/4&185/6&125/15&745/8\\
\bottomrule
\end{tabular}
\end{table}

\begin{figure*}[t]
\centering
\input{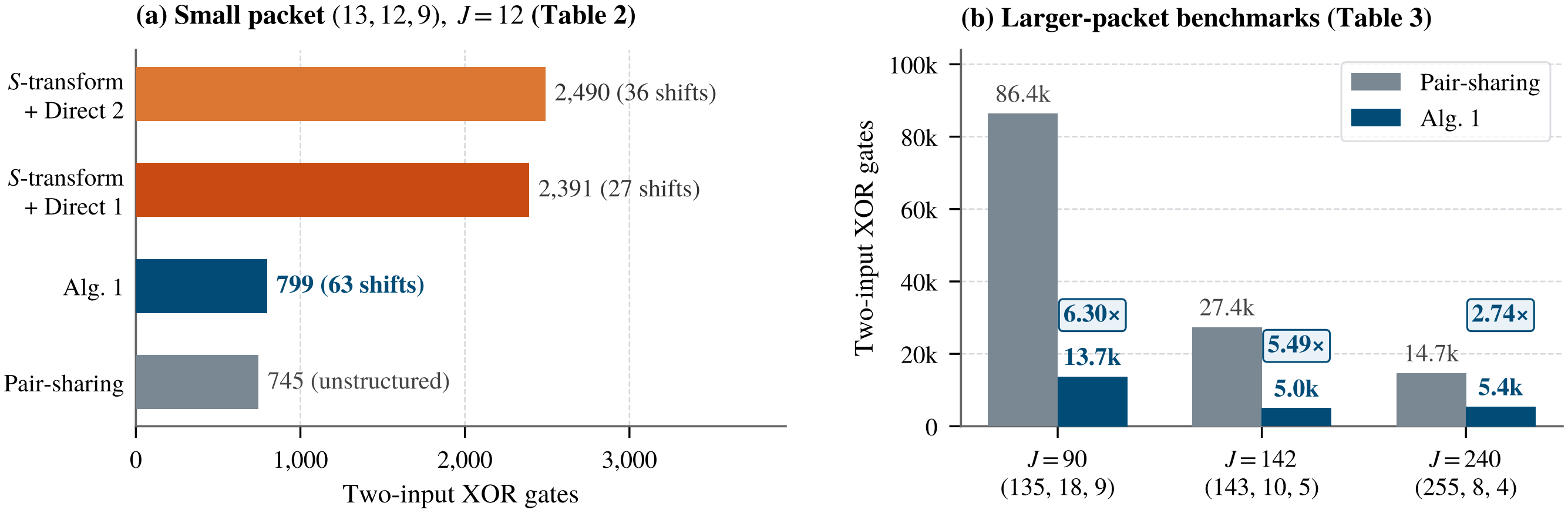}
\caption{Systematic XOR gate counts across packet-size regimes on identical systematic maps. (a) Small-packet benchmark \((L,n,k)=(13,12,9)\), \(J=12\) (Table~\ref{tab:directcircuits}), with wired register-shift counts in parentheses. (b) Large-packet benchmarks \(J=90,142,240\) (Table~\ref{tab:complete}), showing the gate-count advantage of Algorithm~\ref{alg:rec} on the three selected larger-packet instances.}\label{fig:shift-cost}
\end{figure*}

Across all four benchmarks in Table~\ref{tab:directcircuits}, Algorithm~\ref{alg:rec} uses \(6.9\%\)--\(70.8\%\) fewer XOR gates than both \(S\)-transform direct encoders (e.g., \(799\) vs.\ \(2391\) and \(2490\) at \((13,12,9)\)). It is shallower than \(S\)-transform + Direct~2 in all four cases and deeper than \(S\)-transform + Direct~1 in three. At \((13,12,9)\), Algorithm~\ref{alg:rec} schedules \(63\) wired shifts (vs.\ \(27\) and \(36\) on parity columns for the \(S\)-transform encoders) while avoiding dense pre-multiplication \(SM'\) (Fig.~\ref{fig:shift-cost}(a)).

Unstructured global pair sharing uses fewer gates on three of the four \(J\le12\) benchmarks, but more at \((11,10,2)\) (\(185\) vs.\ \(176\)). On the three larger-packet benchmarks in Fig.~\ref{fig:shift-cost}(b) and Table~\ref{tab:complete}, pair sharing requires \(2.74\times\)--\(6.30\times\) as many gates as Algorithm~\ref{alg:rec}. More generally, when \(L=O(J)\) and \(\gamma_h=O(J)\) (as in Corollary~\ref{cor:short-gab}), \eqref{eq:xorschedule} scales linearly in \(J\) as \(O(nkJ)\) for fixed \(n,k\).

All four recurrence circuits in Table~\ref{tab:directcircuits} (\(d_Q=1\)) meet Proposition~\ref{prop:depth} with equality. Alternatively, an iterative hardware realization stores \(O(kL)\) symbols and reuses a shared datapath across parity columns (with multiplexer overhead excluded from the combinational counts).

\subsection{The cost of using more register positions}\label{sec:register-cost}
Choosing a larger divisor \(h\mid x^L-1\) enlarges the packet payload and alters \(Q\). At \(L=15\) and \((n,k)=(4,2)\) (Table~\ref{tab:complete}), replacing \(h=\Phi_{15}\) with \(h=(x^{15}-1)/(x^3-1)\) grows \(J\) from \(8\) to \(12\) bits while cutting \(Q\) from \(28\) to \(12\) gates, lowering amortized cost from \(3.06\) to \(2.38\) XORs per information bit (\(49\) vs.\ \(57\) total gates).

\begin{table}[t]
\centering\footnotesize
\caption{Complete systematic encoders on wider-modulus (\(L=15\)) and large-packet (\(J=90\text{--}240\)) benchmarks. Sh., Ad.\ count register shifts and vector additions, Proj.\ \(Q\) gives the XOR gates of one full projection, and bold marks the smallest XOR gate count in each row.}\label{tab:complete}
\setlength{\tabcolsep}{1.6pt}
\begin{tabular}{@{}rrrrrrr@{}}
\toprule
\multicolumn{2}{@{}c}{Code}&\multicolumn{2}{c}{Alg.~\ref{alg:rec} schedule}&\multicolumn{3}{c@{}}{Systematic circuit (gates/depth)}\\
\cmidrule(r){1-2}\cmidrule(lr){3-4}\cmidrule(l){5-7}
\((L,J)\)&\((n,k)\)&Sh.,Ad.&Proj.\ \(Q\)&Rowwise&Paired&Alg.~\ref{alg:rec}\\
\midrule
\((15,8)\)&\((4,2)\)&5,3&28&87/4&\textbf{48}/4&49/6\\
\((15,12)\)&\((4,2)\)&5,3&12&132/4&59/4&\textbf{57}/4\\
\midrule
\((135,90)\)&\((18,9)\)&117,108&90&303034/9&86365/10&\textbf{13713}/25\\
\((143,142)\)&\((10,5)\)&35,30&142&128775/9&27383/15&\textbf{4991}/13\\
\((255,240)\)&\((8,4)\)&22,18&240&67116/7&14699/13&\textbf{5364}/10\\
\bottomrule
\end{tabular}
\end{table}

In each row of Table~\ref{tab:complete}, all three circuits compute the identical systematic map. On the three larger-packet cases \(L=135,143,255\) (Fig.~\ref{fig:shift-cost}(b)), global pair sharing uses \(6.30\times\), \(5.49\times\), and \(2.74\times\) as many XOR gates as Algorithm~\ref{alg:rec}. With depth-balanced final trees (Appendix~\ref{app:validation}), Algorithm~\ref{alg:rec} is both smaller and shallower at \(L=143\) (\(4991/13\) vs.\ \(27383/15\)) and \(L=255\) (\(5364/10\) vs.\ \(14699/13\)), while trading depth (\(25\) vs.\ \(10\)) for \(6.30\times\) fewer gates at \(L=135\). At \(L=143\), the analytical bound \(30\cdot143+5\cdot142=5000\) refines to \(4991\) gates.

To test cost savings at a \emph{fixed} packet size, Table~\ref{tab:library} fixes \((J,n,k)=(12,4,2)\) and minimizes total XOR gates over vertical concatenations of enumerated recurrence blocks of odd length \(3\le L\le63\). We compare primitive moduli \(h=\Phi_L\) against all eligible divisors \(h\mid x^L-1\) in both \emph{standard register coordinates} (\(L\)-bit state plus \(Q\)) and \emph{quotient coordinates} (\(J\)-bit state reduced modulo \(h\)).

\begin{table}[t]
\centering\footnotesize
\caption{Minimum XOR gate count and winning block structure among concatenations of enumerated recurrence blocks at fixed \((J,n,k)=(12,4,2)\) and odd \(3\le L\le63\) (block costs add).}\label{tab:library}
\setlength{\tabcolsep}{3pt}
\begin{tabular}{@{}llrr@{}}
\toprule
Candidate moduli & Winning structure & Std.\ reg. & Quotient\\
\midrule
Primitive (\(h=\Phi_L\)) & \(2\times(L=9,\Phi_9)\) & 54 & 48\\
All eligible (\(h\mid x^L-1\)) & \(1\times(L=45,\,x^{12}+x^3+1)\) & \textbf{47} & \textbf{43}\\
\bottomrule
\end{tabular}
\end{table}

Allowing all eligible factors cuts minimum gate counts by \(13.0\%\) in standard register coordinates (\(54\to 47\)) and \(10.4\%\) in quotient coordinates (\(48\to 43\)). A single length-45 block with the sparse irreducible trinomial \(h=x^{12}+x^3+1\) outperforms stacking two length-9 primitive blocks and defines an ordinary Gabidulin code over \(A_h\cong\mathbb F_{2^{12}}\), which Section~\ref{sec:gab} benchmarks next.

\section{Extension-field linearity and Gabidulin realizations}\label{sec:gab}
\subsection{Field evaluation and the choice of packet coordinates}
An ordinary Gabidulin code~\cite{Gabidulin1985} represents each packet in \(K=\mathbb F_{q^J}\). Given an \(F\)-linearly independent tuple \(\beta=(\beta_0,\ldots,\beta_{n-1})\in K^n\) (\(1\le k<n\le J\)), the code consists of all evaluations
\[
 \bigl(g(\beta_0),\ldots,g(\beta_{n-1})\bigr),\qquad
 g(Y)=\sum_{j=0}^{k-1}a_jY^{q^j},\quad a_j\in K .
\]
Expanding each symbol in a common \(F\)-basis of \(K\) yields a \(J\times n\) matrix code. Two \(J\times n\) matrix codes \(\mathcal C,\mathcal C'\) are equivalent if \(\mathcal C'=U\mathcal C V\) for some \(U\in\GL_J(F)\) and \(V\in\GL_n(F)\)~\cite{Morrison2014}, where \(U\) changes the packet basis and \(V\) mixes columns.

In our model, packets lie in \(A_h\) rather than \(K\). When \(h\) is irreducible, \(A_h\cong K\) and every admissible tuple gives an ordinary (\(s=1\)) or generalized (\(\gcd(s,J)=1\)) Gabidulin code. When \(h\) is reducible, it is unclear a priori whether the code is \(K\)-linear or Gabidulin-equivalent (for primitive roots, \cite[Th.~5]{Zhai2026} decomposes the code into smaller Gabidulin codes under fixed interfaces). Classical Gabidulin tests such as~\cite[Th.~4.8]{HorlemannMarshall2017} already assume \(K\)-linearity. Below, we show that for quotient Moore codes, both questions collapse into one invariant: whether the parity-operator algebra is a field.

\subsection{Parity algebras and field-linear representations}
Column mixing \(V\) obscures hidden \(K\)-linearity under equivalences \(U\mathcal C V\). Passing to systematic form collects all packet-to-parity maps into a single operator algebra that is invariant under \(V\) and conjugated by \(U\). For an admissible tuple \(f\), the Moore code \(\mathcal C=\mathcal C_k(A_h,f)\) has generator \(G=(f_i^{q^j})_{0\le j<k,\,0\le i<n}\), whose first \(k\) columns \(G_0\) are invertible over \(A_h\). Writing \(b_{jt}\in A_h\) (\(0\le j<k\), \(0\le t<n-k\)) for the systematic parity coefficients, define
\begin{equation}\label{eq:gab-algebra}
 G_0^{-1}G=[I_k\mid B],\qquad D_k=F[b_{jt}:j,t]\subseteq A_h .
\end{equation}
With \(M_b(a)=ba\), the operators \(M_{b_{jt}}\) generate a faithful copy of \(D_k\) inside \(\operatorname{End}_F(A_h)\). For any systematic matrix code \(\mathcal C\) on \(W=F^J\), let \(\mathcal A(\mathcal C)\subseteq\operatorname{End}_F(W)\) be the unital \(F\)-algebra generated by all information-to-parity packet maps. We say \(\mathcal C\) admits a \(K\)-linear representation if it is equivalent to the \(F\)-basis expansion of a \(K\)-linear subspace of \(K^n\).

\begin{proposition}\label{prop:parity-invariant}
Let \(\mathcal C\) be an \(F\)-linear \(J\times n\) code of dimension \(Jk\) and minimum rank distance \(n-k+1\), with \(1\le k<n\). Taking the first \(k\) columns as information coordinates, its parity operator algebra satisfies
\[
 \mathcal A(U\mathcal C V)=U\mathcal A(\mathcal C)U^{-1}
\]
for all \(U\in\GL_J(F)\) and \(V\in\GL_n(F)\). Moreover, \(\mathcal C\) admits an \(\mathbb F_{q^J}\)-linear representation if and only if \(\mathcal A(\mathcal C)\) is a field.
\end{proposition}

This algebra also determines the left idealiser \(\{S\in\operatorname{End}_F(A_h):S\mathcal C\subseteq\mathcal C\}\)~\cite{Lunardon2017}: since the \(k\) systematic inputs vary independently, the left idealiser equals the centralizer \(\operatorname{End}_{D_k}(A_h)\). Over a single field \(K\), Liebhold and Nebe~\cite[Lem.~4.1, Prop.~4.4, Th.~4.5]{LiebholdNebe2016} identified the minimal defining subfield \(F[\beta_1/\beta_0,\ldots,\beta_{n-1}/\beta_0]\) and both idealisers. Lemma~\ref{lem:gab-residues} extends this recovery to products of residue fields, and a Newton lift recovers \(z\in A_h\) on consecutive powers.

For any admissible tuple \(f\) and Frobenius step \(s\ge1\) coprime to every irreducible factor degree of \(h\), let \(\mathcal C_{k,s}(A_h,f)\) have generator \(G_s=(f_i^{q^{sj}})_{0\le j<k,\,0\le i<n}\), parity block \((G_s)_0^{-1}G_s=[I_k\mid B_s]\), and parity algebra \(D_s=F[(B_s)_{jt}:j,t]\subseteq A_h\) (with \(D_1=D_k\)). On consecutive powers, even the first parity column generates all of \(A_h\).

\begin{proposition}\label{prop:consecutive-algebra}
If \(1\le k<n\le\rho_h\), \(s\ge1\) satisfies \(\gcd(s,\deg g)=1\) for every irreducible factor \(g\mid h\), and \(f_i=z^i\) for \(0\le i<n\), then even the first parity column of the step-\(s\) systematic Moore generator generates the entire packet algebra: \(F[(B_s)_{00},\ldots,(B_s)_{k-1,0}]=D_s=A_h\).
\end{proposition}

Propositions~\ref{prop:parity-invariant} and~\ref{prop:consecutive-algebra} are proved in Appendix~\ref{app:identity}. Recall that a generalized Gabidulin code over \(K\) uses Frobenius exponents \(q^{tj}\) in its Moore rows for some step \(t\) coprime to \(J\) (with \(t=1\) giving an ordinary Gabidulin code). The next theorem characterizes extension-field linearity for every admissible step.

\begin{theorem}\label{thm:ordinary}
Let \(h\mid x^L-1\), \(1\le k<n\), let \(s\ge1\) satisfy \(\gcd(s,\deg g)=1\) for every irreducible factor \(g\mid h\), and let \(f\in A_h^n\) be admissible modulo every irreducible factor of \(h\). For \(\mathcal C=\mathcal C_{k,s}(A_h,f)\) and \(K=\mathbb F_{q^J}\), the following three conditions are equivalent:
\begin{enumerate}
\item \(D_s\) is a field;
\item \(\mathcal C\) is equivalent to a generalized Gabidulin code over \(K\) for some step \(t\) coprime to \(J\);
\item \(\mathcal C\) admits a \(K\)-linear representation.
\end{enumerate}
When \(s=1\), these three conditions are further equivalent to \(\mathcal C\) being equivalent to an ordinary Gabidulin code over \(K\). In particular, for consecutive powers \(f_i=z^i\), these conditions hold if and only if \(h\) is irreducible.
\end{theorem}
\begin{proof}
The implication \(2)\Rightarrow 3)\) is immediate because every generalized Gabidulin code is \(K\)-linear, and Proposition~\ref{prop:parity-invariant} together with the faithful representation \(b\mapsto M_b\) yields \(3)\Rightarrow 1)\).

Conversely, suppose \(D_s\) is a field of degree \(d=[D_s:F]\). By admissibility, \(f_0\) is a unit in \(A_h\); dividing every point by \(f_0\) scales each row of the step-\(s\) Moore generator by a unit and preserves the systematic parity block \(B_s\). Fix an irreducible factor \(g\mid h\). Reduction modulo \(g\) embeds \(D_s\) into \(F[x]/(g)\), so \(d\mid\deg g\) and hence \(\gcd(s,d)=1\). By Lemma~\ref{lem:gab-residues}, each normalized residue \((f_i/f_0)\bmod g\) has a unique preimage \(v_i\in D_s\); the elements \(v_0,\ldots,v_{n-1}\) are \(F\)-linearly independent, and their step-\(s\) Moore generator has parity block \(B_s\) because both blocks agree in \(F[x]/(g)\).

Since \(A_h\) is a \(D_s\)-vector space of dimension \(r=J/d\), we have \(d\mid J\), so there exists an \(F\)-embedding \(\iota:D_s\hookrightarrow K\). Let \(P\) be the product of all primes dividing \(J\) but not \(d\), and choose \(t\ge1\) via the Chinese remainder theorem with \(t\equiv s\pmod d\) and \(t\equiv 1\pmod P\) (taking \(t=1\) when \(s=1\)); then \(\gcd(t,J)=1\) and \(x\mapsto x^{q^t}\) agrees with \(x\mapsto x^{q^s}\) on \(D_s\). Fixing a \(D_s\)-basis \(a_1,\ldots,a_r\) of \(A_h\) and an \(\iota(D_s)\)-basis \(w_1,\ldots,w_r\) of \(K\), taking \(V=I_n\), and defining the \(F\)-linear isomorphism \(U:A_h\to K\) by
\[
 U\Bigl(\sum_{\ell=1}^r c_\ell a_\ell\Bigr)
       =\sum_{\ell=1}^r\iota(c_\ell)w_\ell,\qquad c_\ell\in D_s ,
\]
gives \(U(ba)=\iota(b)U(a)\) for every \(b\in D_s\). The transformed code therefore has systematic parity block \(\iota(B_s)\), matching the step-\(t\) generalized Gabidulin code (ordinary when \(s=1\)) on the ordered points \(\beta_i=\iota(v_i)\), proving \(1)\Rightarrow 2)\). Finally, for consecutive powers \(f_i=z^i\), Proposition~\ref{prop:consecutive-algebra} gives \(D_s=A_h\), which is a field if and only if \(h\) is irreducible.
\end{proof}

For \(s>1\), a field \(D_s\) need not give an ordinary Gabidulin code (verified at \(J=n=5,k=2,s=2\) in Appendix~\ref{app:identity}). When \(D_s\) is not a field, condition~3) excludes every \(K\)-linear MRD code, including \(K\)-linear twisted Gabidulin codes~\cite{Sheekey2016}. Entrywise \(F\)-automorphisms preserve all three conditions, so Theorem~\ref{thm:ordinary} also holds under semilinear equivalence. Matrix transposition preserves the \(J\times n\) shape only when \(J=n\), where admissibility already forces \(h\) to be irreducible. Directly in packet coordinates, closing an \(F\)-basis of \(D_s\) under multiplication by \((B_s)_{jt}\) and forming the Frobenius map \(\sigma(v)=v^q\) tests fieldness: \(D_s\) is a field iff \(\ker\sigma=\{0\}\) and \(\dim_F\ker(\sigma-I)=1\).

Next, let \(K_1,\ldots,K_u\) be extensions of \(F\) with \(\sum_{\ell=1}^u[K_\ell:F]=J\). Vertically stacking independent \((n,k)\) \(K_\ell\)-linear MRD codes yields an \(F\)-linear \(J\times n\) MRD code. Corollary~\ref{cor:repeated-stack} characterizes when an arbitrary \(A_h\)-linear MRD code decomposes into such a stack.

\begin{corollary}\label{cor:repeated-stack}
Let \(\mathcal C\subseteq A_h^n\) be an \(A_h\)-linear MRD code of \(F\)-dimension \(Jk\) and minimum rank distance \(n-k+1\) (\(1\le k<n\)) with systematic parity-coefficient algebra \(D=F[b_{jt}]\subseteq A_h\). Then \(\mathcal C\) is equivalent to a vertical stack of independent extension-field-linear MRD codes if and only if \(D\) is reduced (contains no nonzero nilpotent elements). In particular, for consecutive powers \(1,z,\ldots,z^{n-1}\) and any admissible step \(s\), \(\mathcal C_{k,s}(A_h,1,z,\ldots,z^{n-1})\) admits such a vertical-stack representation if and only if \(h\) is squarefree.
\end{corollary}
\begin{proof}
In any vertical stack of independent \(K_\ell\)-linear MRD codes, each constituent has a systematic generator over \(K_\ell\) (by minimum distance \(n-k+1\)), so every systematic parity operator of the stack is block diagonal with multiplication by an element of \(K_\ell\) on block \(\ell\). Its operator algebra therefore embeds into \(\prod_\ell K_\ell\), which contains no nonzero nilpotents; by Proposition~\ref{prop:parity-invariant}, equivalence preserves nilpotence, giving necessity.

Conversely, if \(D\) is reduced, then as a finite commutative reduced \(F\)-algebra it splits as \(D\cong\prod_{\ell=1}^u E_\ell\) into finite extension fields \(E_\ell/F\). Letting \(\varepsilon_1,\ldots,\varepsilon_u\) be the corresponding primitive idempotents decomposes \(A_h=\bigoplus_{\ell=1}^u \varepsilon_\ell A_h\), where each summand \(\varepsilon_\ell A_h\) is an \(E_\ell\)-vector space. Choosing an \(E_\ell\)-basis on each summand turns every parity coefficient \(b_{jt}\in D\) into \(E_\ell\)-scalar multiplication on each coordinate; because the \(k\) systematic inputs vary independently across coordinates, \(\mathcal C\) splits into a vertical stack of independent \(E_\ell\)-linear codes, each inheriting minimum rank distance \(n-k+1\) and hence forming an \((n,k)\) MRD code. Finally, on consecutive powers Proposition~\ref{prop:consecutive-algebra} gives \(D_s=A_h\), which is reduced if and only if \(h\) is squarefree.
\end{proof}

We next relax consecutive powers and allow arbitrary evaluation points in a fixed ring \(A_h\) (or register length \(L\)) to find the maximum \(K\)-linear packet size \(J_{\rm G}\).

\begin{corollary}\label{cor:ordinary-choice}
For \(h=\prod_r g_r^{u_r}\) with distinct monic irreducible factors \(g_r\), set \(m_r=\deg g_r\), \(d_0=\gcd_r m_r\), and \(J=\deg h\). For \(1\le k<n\), an \(A_h\)-linear code of \(F\)-dimension \(Jk\) and minimum rank distance \(n-k+1\) admitting a \(K\)-linear representation exists if and only if \(d_0\ge n\). Whenever \(d_0\ge n\), an admissible tuple in \(A_h^n\) attains these parameters with an ordinary Gabidulin representation.
\end{corollary}
\begin{proof}
Let \(\mathcal C\) be any such \(A_h\)-linear code. By the distance and dimension argument in Theorem~\ref{thm:boundary}, projection onto the first \(k\) packets is an \(A_h\)-linear isomorphism, so \(\mathcal C\) has a systematic generator \([I_k\mid B]\) over \(A_h\). Because multiplication represents \(A_h\) faithfully, Proposition~\ref{prop:parity-invariant} implies that \(D=F[B_{jt}:j,t]\subseteq A_h\) is a field. Setting \(d=[D:F]\) and restricting inputs to \(D^k\) produces a subcode in \(D^n\) of \(F\)-dimension \(dk\) and minimum distance at least \(n-k+1\); expanding its packets in an \(F\)-basis of \(D\) preserves rank, so the row Singleton bound in Theorem~\ref{thm:boundary} yields \(n\le d\). Since reduction modulo each \(g_r\) embeds \(D\) into \(F[x]/(g_r)\), we have \(d\mid m_r\) for every \(r\), whence \(n\le d\le d_0\).

Conversely, if \(d_0\ge n\), choose an irreducible polynomial \(H\in F[Y]\) of degree \(d_0\), pick a root of \(H\) in each residue field \(F[x]/(g_r)\), and Hensel-lift it to a root modulo \(g_r^{u_r}\). Combining these lifts via the Chinese remainder theorem yields a root \(w\in A_h\) generating a subfield \(F[w]\cong\mathbb F_{q^{d_0}}\). The tuple \(1,w,\ldots,w^{n-1}\) is admissible, and its systematic parity coefficients lie in \(F[w]\) and therefore generate a field; Theorem~\ref{thm:ordinary} gives the required ordinary Gabidulin representation.
\end{proof}

\begin{remark}
For a fixed \(h\) with \(d_0\ge n\), constructing the ordered evaluation tuple of Corollary~\ref{cor:ordinary-choice} requires expected \(O(J^6\log q)\) operations over \(F\) using standard polynomial arithmetic (Appendix~\ref{app:identity}). This one-time preprocessing serves every message subsequently encoded with that tuple.
\end{remark}

At fixed \(q,L,n,k\), let \(J_{\rm G}\) be the largest packet size of an \(\mathbb F_{q^J}\)-linear quotient MRD code in a length-\(L\) register. Writing \(L=p^a\ell\) (\(p\nmid\ell\)), Corollary~\ref{cor:ordinary-choice} gives
\begin{equation}\label{eq:gab-maximum}
 J_{\rm G}=p^a\max_{e\ge n}
 \sum_{\substack{t\mid\ell,\ t>1\\ e\mid\operatorname{ord}_t(q)}}\varphi(t),
\end{equation}
attained by an ordinary Gabidulin code whenever \(J_{\rm G}>0\). At \(q=2, L=143, n=10\), the qualifying factor degrees are \(10,12,60,60\). Taking \(12,60,60\) gives \(J_{\rm G}=132\), whereas all four give \(J_{\max}=142\) with gcd \(2\); hence no \(142\)-bit quotient-linear MRD code in this register is \(\mathbb F_{2^{142}}\)-linear.

\subsection{Realizing prescribed field-linear and Gabidulin codes}
Conversely, circular shifts can realize \emph{every} fixed systematic \(K\)-linear code \([I_k\mid B]\) over \(K=\mathbb F_{q^J}\), including any prescribed ordinary, generalized, or \(K\)-linear twisted Gabidulin code on its exact ordered tuple \(\beta\) (essential since changing \(\operatorname{span}_F(\beta)\) can alter equivalence~\cite{SchmidtZhou2018}). Writing each field multiplier as a polynomial in a generator (cf.~\cite{Wu2002}), Proposition~\ref{prop:given-gab} gives the exact encoder and shortest register lengths.

\begin{proposition}\label{prop:given-gab}
Every fixed systematic \(K\)-linear code over \(K=\mathbb F_{q^J}\) with generator \([I_k\mid B]\)---in particular, every prescribed ordinary, generalized, or \(K\)-linear twisted Gabidulin code on its original ordered evaluation points---admits a systematic circular-shift encoder. Among degree-\(J\) irreducible packet moduli (\(J\ge2\)), a fixed modulus \(h\) with root \(z\in K\) has shortest register length \(L_h=\operatorname{ord}(z)\) satisfying \(h\mid x^L-1\); allowing the degree-\(J\) irreducible modulus \(h\) to vary, the shortest register length is
\begin{equation}\label{eq:min-gab-length}
 L_{\min}(q,J)=\min\{m>1:\gcd(m,q)=1,\ \operatorname{ord}_m(q)=J\}.
\end{equation}
If, in addition, every nonzero parity entry \(b_{jt}\) must act by a single unscaled circular shift, let \(d_B\) be the least common multiple of their multiplicative orders in \(K^*\) (with \(d_B=1\) when \(B=0\)). The shortest length under this single-shift constraint is
\begin{equation}\label{eq:single-gab-length}
 \min\{m>1:m\mid q^J-1,\ \operatorname{ord}_m(q)=J,\ d_B\mid m\}.
\end{equation}
\end{proposition}
\begin{proof}
A root \(z\in K\) of multiplicative order \(m\) has Frobenius orbit of size \(\operatorname{ord}_m(q)\), and its minimal polynomial \(h\) divides \(x^L-1\) if and only if \(m\mid L\). Conversely, every \(m\) in~\eqref{eq:min-gab-length} produces a degree-\(J\) irreducible factor of \(\Phi_m\) with a root \(z\in K\). Expanding each parity coefficient in the basis \(1,z,\ldots,z^{J-1}\) as \(b_{jt}=p_{jt}(z)\) with \(\deg p_{jt}<J\) (and \(p_{jt}=0\) when \(b_{jt}=0\)), the encoder copies the first \(k\) packets and computes the parity packets via
\begin{equation}\label{eq:gab-systematic}
 \mathbf c_{k+t}=Q\sum_{j=0}^{k-1}p_{jt}(C_L)P\mathbf m_j,
 \qquad 0\le t<n-k .
\end{equation}
Each nonzero term of \(p_{jt}\) contributes one fixed circular shift scaled by its scalar coefficient in \(F\) (over \(\mathbb F_2\), simply an XOR of shifted register vectors). Reducing modulo \(h\) maps \(p_{jt}(C_L)\) to multiplication by \(b_{jt}\), so~\eqref{eq:gab-systematic} reproduces the exact prescribed field symbols at every position. Finally, a single unscaled shift realizes multiplication by \(b\ne0\) if and only if \(b\in\langle z\rangle\) (seen by acting on \(1\in K\)). Because the cyclic group \(K^*\) has a unique subgroup of each order \(m\mid q^J-1\), this subgroup contains every nonzero \(b_{jt}\) if and only if \(d_B\mid m\), establishing~\eqref{eq:single-gab-length}.
\end{proof}

For example, take \(k=2\) over \(\mathbb F_{16}=\mathbb F_2[\alpha]/(\alpha^4+\alpha+1)\) on \((1,\alpha,\alpha^2+1,\alpha^3+\alpha^2)\), whose parity columns are \((\alpha^{14},\alpha^5)^T\) and \((\alpha^{13},\alpha^{14})^T\). With \(L_{\min}(2,4)=5\) and \(z=\alpha^3\),
\[
 \alpha^{14}=1+z,\qquad \alpha^5=z^2+z^3,\qquad \alpha^{13}=1+z^2,
\]
realizing both parity columns with sums of two shifts. Requiring a single shift per entry raises the length to \(\operatorname{ord}(\alpha^{14})=15\) (\(z=\alpha\), shifts \((14,5)\) and \((13,14)\)). Both map \((1,\alpha^2)\) to \((1,\alpha^2,\alpha,\alpha^{12})\) (Fig.~\ref{fig:gab-words}, Appendix~\ref{app:validation}). Algorithmically, \(L_h\) is found by dividing prime factors out of a factored multiple \(M\) (such as \(q^J-1\)) while \(x^{M/p}\equiv 1\bmod h\), and~\eqref{eq:min-gab-length}--\eqref{eq:single-gab-length} follow by testing divisors in increasing order (with fixed input/output basis conversions if an external basis is prescribed).

In the single-shift regime, each parity packet uses at most \(k\) shifts, \(k-1\) additions, and one projection \(Q\). Next, a sparse trinomial factor of \(\Phi_{7^a}\)~\cite{OliveiraReis2021} (irreducible also by~\cite[Th.~3.35]{LidlNiederreiter1997}) yields an explicit infinite binary family.

\begin{corollary}\label{cor:short-gab}
Over \(\mathbb F_2\), set \(r=7^{a-1}\) (\(a\ge1\)), \(J=3r\), and \(h=x^{3r}+x^r+1\). For every \(1\le k<n\le J\) and every Frobenius step \(s\ge1\) with \(\gcd(s,J)=1\), consecutive powers of \(z\) yield a generalized Gabidulin code (ordinary when \(s=1\)) in a register of length \(L=7J/3\), satisfying \(L/L_{\min}(2,J)<7/6\). Under binary fixed shift wiring, the systematic encoder of Algorithm~\ref{alg:rec} requires at most
\[
 \frac{7J}{3}\left[\binom{k}{2}+(n-k)(k-1)\right]+3J(n-k)
\]
two-input XOR gates per message---which is \(O(nkJ)\)---and unrolled combinational XOR depth at most \(n+k-1\) for \(k\ge2\) (and at most \(2\) for \(k=1\)).
\end{corollary}
\begin{proof}
Any root \(\xi\) of \(h\) satisfies \(\xi^r\ne1\) and \((\xi^r)^7=1\), forcing \(\operatorname{ord}(\xi)=7^a\). Appendix~\ref{app:identity} verifies that \(\operatorname{ord}_{7^a}(2)=3r\), which proves both that \(h\) is irreducible and that \(h\mid x^{7r}-1\). For any odd \(J>1\) and \(m=L_{\min}(2,J)\), \(J\) divides the even integer \(\varphi(m)\), so \(2J\le\varphi(m)<m\) and hence \(L/m<7/6\). Appendix~\ref{app:identity} further gives a rowwise implementation of \(Q\) in which every output bit sums four register positions, yielding \(\gamma_h\le 3J\) and balanced-tree depth \(d_Q\le2\). Substituting \(L=7J/3\), \(\gamma_h\le 3J\), and \(d_Q\le2\) into~\eqref{eq:xorschedule} and Proposition~\ref{prop:depth} completes the proof.
\end{proof}

Every packet size \(J=3\cdot 7^{a-1}\) in Corollary~\ref{cor:short-gab} is odd and exceeds \(1\). Since \(\varphi(L')\) is even for all \(L'>2\), single-register primitive-root encoders can never attain these packet sizes.

Figure~\ref{fig:family-regions} maps the code classes realized by our framework under matrix equivalence \(X\mapsto UXV\), with binary witnesses for regions (a)--(h). Within framework MRD codes, the parity algebra \(D\) induces three disjoint classes:
\begin{itemize}
\item \emph{\(D\) a field}: all \(K\)-linear MRD codes (Propositions~\ref{prop:parity-invariant} and~\ref{prop:given-gab}), including ordinary Gabidulin (a)--(b), non-ordinary generalized Gabidulin (c) via Theorem~\ref{thm:ordinary}, and non-Gabidulin \(K\)-linear MRD codes such as~\cite[Example~5.10]{HorlemannMarshall2017} in (d).
\item \emph{\(D\) reduced, not a field}: field-linear MRD stacks without a single-\(K\)-linear representation (Corollary~\ref{cor:repeated-stack}), including primitive-root stacks (e) and non-primitive stacks (f) (at \(L=15,h=\Phi_{15}\Phi_5\), \(D\cong\mathbb F_{16}^3\), unattainable by degree-12 primitive moduli \(L'=13,21\)).
\item \emph{\(D\) nonreduced}: quotient-linear MRD codes admitting no independent extension-field-linear MRD stack representation, including repeated-factor consecutive-power codes such as (g).
\end{itemize}
Single-register primitive-root codes \(\mathcal P\)~\cite{Zhai2026} occupy only (a) and (e), while non-commutative parity algebras lie outside the framework. On the non-MRD side, region (h) reflects Proposition~\ref{prop:given-gab} for arbitrary systematic \(K\)-linear codes.

\begin{figure*}[t]
\centering
\input{data/figures/family_regions}
\caption{Code classes realized by our circular-shift framework under matrix equivalence \(X\mapsto UXV\) (parameters \(L,J,n,k\) vary across witnesses), paired with representative realizable binary examples. Colored regions (a)--(h) are realizable within the framework (blue: framework MRD codes stratified into \(D\) a field, \(D\) reduced non-field, and nonreduced \(D\); purple dashed: all systematic \(K\)-linear codes via Proposition~\ref{prop:given-gab}; red dashed \(P\): Zhai et al.'s single-register primitive-root family); ``all \(K\)-linear MRD'' and ``all systematic \(K\)-linear'' refer to codes realized when an appropriate degree-\(J\) irreducible modulus may be chosen via Proposition~\ref{prop:given-gab}. The left outer gray region lies outside the commutative quotient/\(K\)-linear framework, while the right non-MRD gray region is left unclassified.}\label{fig:family-regions}
\end{figure*}

\subsection{Distribution of the shortest binary register lengths}
\begin{figure*}[t]
\centering
\input{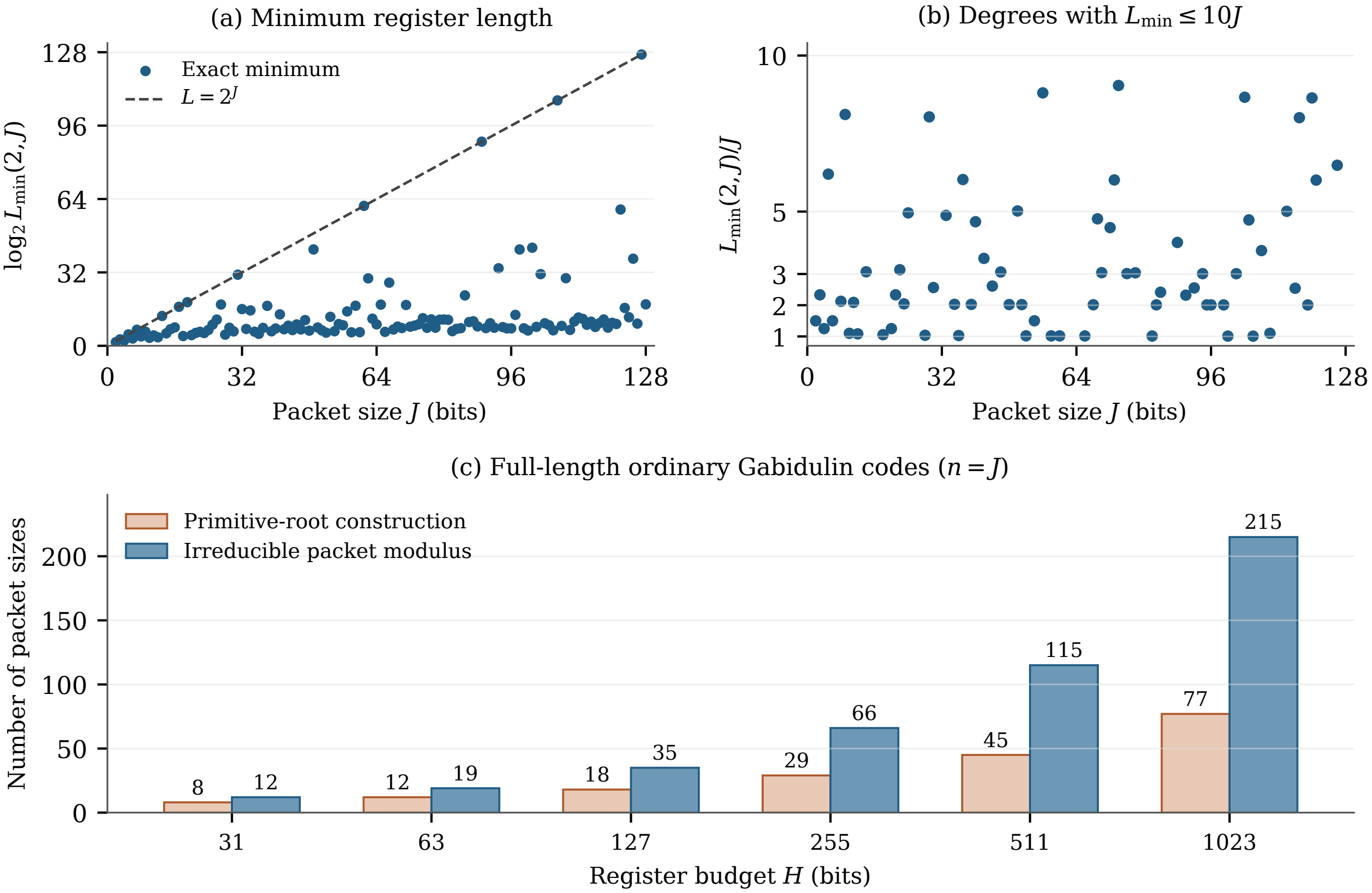}
\caption{Minimum binary register length \(L_{\min}(2,J)\) for field representations, and the number of packet sizes supporting full-length ordinary Gabidulin codes under a common register budget. Each integer \(J\ge2\) is counted once.}\label{fig:minlength}
\end{figure*}

For \(q=2\), \(L_{\min}(2,J)\) is OEIS A212953~\cite{OEISA212953}. When \(J\) is prime, \(L_{\min}(2,J)\) is simply the smallest prime factor of \(2^J-1\) (e.g., \(23, 8191, 47\) for \(J=11,13,23\)). Figure~\ref{fig:minlength}(a)--(b) plots \(L_{\min}(2,J)\) for \(2\le J\le 128\) and highlights \(L_{\min}(2,J)\le 10J\); Table~\ref{tab:lengthratios} summarizes counts from enumerating \(\operatorname{ord}_m(2)\) over all odd \(3\le m\le 12360\).

\begin{table}[t]
\centering\footnotesize
\caption{Number of binary packet sizes with \(L_{\min}(2,J)\le CJ\). Each integer size in the indicated range has equal weight.}\label{tab:lengthratios}
\begin{tabular}{@{}lrrrrr@{}}
\toprule
Range of \(J\) & Total & \(C=2\) & \(C=3\) & \(C=5\) & \(C=10\) \\
\midrule
\(2\le J\le128\) & 127 & 18 & 39 & 56 & 70 \\
\(2\le J\le1236\) & 1235 & 88 & 286 & 432 & 567 \\
\bottomrule
\end{tabular}

\end{table}

Under a register-length budget \(L\le H\), Fig.~\ref{fig:minlength}(c) counts how many packet sizes \(J\ge2\) support full-length ordinary Gabidulin codes (\(n=J\)). Primitive-root encoding~\cite{Zhai2026} requires \(\varphi(m)=\operatorname{ord}_m(2)=J\) for some odd \(m\le H\), whereas a degree-\(J\) irreducible factor of \(\Phi_m\) requires only \(\operatorname{ord}_m(2)=J\). This expands supported packet sizes from \(29\) to \(66\) at \(H=255\) (including \(J=119\) at \(m=239\)) and from \(77\) to \(215\) at \(H=1023\) (including \(J=495\) at \(m=991\)), reaching \(J=226\) and \(J=1018\), respectively. By Proposition~\ref{prop:given-gab}, every size on the irreducible-modulus curve supports any prescribed systematic \(\mathbb F_{2^J}\)-linear map under sums of shifts, while single-shift realization is governed by~\eqref{eq:single-gab-length}.

Although Corollary~\ref{cor:short-gab} furnishes arbitrarily large packet sizes with linear overhead \(L_{\min}(2,J)\le 7J/3\), the next proposition shows that for almost all packet sizes \(L_{\min}(2,J)\) grows superlinearly yet subexponentially.

\begin{proposition}\label{prop:length-density}
For every fixed \(C>0\) and \(\varepsilon>0\), the proportion of integers \(2\le J\le X\) satisfying
\[
              CJ<L_{\min}(2,J)<2^{\varepsilon J}
\]
tends to \(1\) as \(X\to\infty\).
\end{proposition}
\begin{proof}
Let \(\omega(m)\) denote the number of distinct prime factors of \(m\). By the Hardy--Ramanujan theorem~\cite{HardyRamanujan1917}, for any fixed integer \(r\), only \(o(X)\) integers \(m\le X\) satisfy \(\omega(m)\le r\). For an odd integer \(m=\prod_{i=1}^r p_i^{a_i}\), each \(\varphi(p_i^{a_i})\) is even, so
\[
 \operatorname{ord}_m(2)\le\operatorname{lcm}_i\varphi(p_i^{a_i})
 \le \frac{\varphi(m)}{2^{r-1}} .
\]
If \(m=L_{\min}(2,J)\le CJ\), then \(2^{r-1}\le m/J\le C\), bounding \(r\) by a constant depending only on \(C\). Since distinct \(J\le X\) yield distinct integers \(m=L_{\min}(2,J)\le CX\) (each satisfying \(\operatorname{ord}_m(2)=J\)), only \(o(X)\) such \(J\) can satisfy \(L_{\min}(2,J)\le CJ\).

For the upper bound, factor \(J=\prod_{i=1}^r d_i\) into pairwise coprime prime powers. Because \(\operatorname{ord}_{2^{d_i}-1}(2)=d_i\), the integer \(m=\operatorname{lcm}_i(2^{d_i}-1)\) satisfies \(\operatorname{ord}_m(2)=J\). Since each \(d_i\ge2\),
\[
 \frac{\log_2 L_{\min}(2,J)}{J}
 <\frac{\sum_{i=1}^r d_i}{J}\le\frac{r}{2^{r-1}},
\]
which vanishes as \(r\to\infty\). Applying the Hardy--Ramanujan estimate to \(r=\omega(J)\) completes the proof.
\end{proof}

\subsection{Encoding costs for specified Gabidulin codes}\label{sec:costs}
We next benchmark Algorithm~\ref{alg:rec} on concrete extension-field Gabidulin codes against field-arithmetic and structured-multiplier baselines. Using the Table~\ref{tab:library} winner \(L=45\), \(K=\mathbb F_2[z]/(z^{12}+z^3+1)\) (\(J=12\)) with \((n,k)=(4,2)\), Table~\ref{tab:fields} compares three systematic maps in the polynomial basis: ordinary consecutive powers (\(s=1\)), step-5 consecutive powers (\(s=5\)), and a nonconsecutive step-5 Hankel map~\cite[Thm.~11]{Neri2020}. For \(s=1\) on \((1,z,z^2,z^3)\), the parity block is
\[
 B=\begin{pmatrix} z^3 & z^4+z^5\\ z+z^2 & z^2+z^3+z^4 \end{pmatrix}.
\]

\begin{table}[t]
\centering\footnotesize
\caption{Two-input XOR gates per codeword at \(q=2,J=12,n=4,k=2\) over \(K=\mathbb F_2[z]/(z^{12}+z^3+1)\). Each column fixes one systematic binary map (step 5 uses Frobenius exponent \(q^5\), \(\gcd(5,12)=1\)); bold marks the minimum gate count per column.}\label{tab:fields}
\setlength{\tabcolsep}{2.5pt}
\begin{tabular}{@{}lrrr@{}}
\toprule
&\multicolumn{2}{c}{Consecutive (Alg.~\ref{alg:rec})}&Nonconsec.\\
\cmidrule(lr){2-3}\cmidrule(l){4-4}
Implementation&Ordinary&Step 5&Step 5, Hankel\\
\midrule
\multicolumn{4}{@{}l}{\emph{Baselines (binary and field-arithmetic synthesis)}}\\
Separate binary output rows&96&203&340\\
Share powers of \(z\)&81&194&280\\
Three constant products (power-sharing)&---&---&232\\
Global binary pair-sharing~\cite{Paar1997}&46&\textbf{67}&\textbf{137}\\
\midrule
\multicolumn{4}{@{}l}{\emph{Proposed structured recurrence (Algorithm~\ref{alg:rec})}}\\
Register recurrence (\(L=45\))&47&120&---\\
Quotient recurrence (\(J=12\))&\textbf{43}&71&---\\
\bottomrule
\end{tabular}
\end{table}

At \(s=1\), the length-45 register recurrence uses five shifts and \(47\) XOR gates, while the quotient recurrence uses \(43\) gates---\(46.9\%\) below power sharing (\(81\)) and slightly below global pair sharing~\cite{Paar1997} (\(46\)). At \(s=5\), the register recurrence simplifies to \(120\) gates and the quotient recurrence to \(71\) gates---\(63.4\%\) below power sharing (\(194\)) and close to global pair sharing (\(67\)). On the nonconsecutive Hankel tuple (right column, Appendix~\ref{app:validation}), Algorithm~\ref{alg:rec} does not apply; three power-sharing constant multipliers use \(232\) gates and global pair sharing uses \(137\). Because the middle and right columns represent different systematic maps, cross-column differences reflect applicability and map dependence rather than a like-for-like reduction; nonconsecutive tuples rely on Proposition~\ref{prop:given-gab} or structured multipliers.

Classical extension-field methods include Silva and Kschischang's erasure-based systematic encoder~\cite[Sec.~V-A]{Silva2009} (\(O((n-k+1)^2)\) operations in \(K\) in a normal basis) and Puchinger and Wachter-Zeh's fast linearized interpolation and evaluation~\cite{Puchinger2018}. Converting their field-operation counts into binary XOR gates additionally depends on explicit finite-field arithmetic and basis-conversion circuits.

To synthesize the architectural trade-offs across Sections~\ref{sec:systematic} and~\ref{sec:gab}, Table~\ref{tab:encoder-summary} compares the binary shift and XOR costs of the two coefficient-input direct schedules against our three systematic circular-shift encoders, whose applicability depends on the evaluation tuple and parity-coefficient structure.

\begin{table*}[t]
\centering\footnotesize
\caption{Binary encoding schedules under fixed shift wiring. The two native direct encoders and Algorithm~\ref{alg:rec} count total cost across all \(n\) outputs; the final two rows count cost per parity packet \(k+t\) after copying the first \(k\) packets.}\label{tab:encoder-summary}
\setlength{\tabcolsep}{4pt}
\begin{tabularx}{\textwidth}{@{}p{.17\textwidth}p{.24\textwidth}p{.16\textwidth}X@{}}
\toprule
Encoder & Input and points & Scheduled shifts & XOR gates and depth\\
\midrule
\multicolumn{4}{@{}l}{\emph{Non-systematic prior encoders~\cite{Zhai2026} (coefficient input, total across all \(n\) outputs)}}\\
Direct 1~\cite{Zhai2026} & Coeff.\ input, consecutive powers, \(h=\Phi_L\) & \(k(n-1)\) nonidentity & \(n(kL-1)\) XORs. Balanced sums then \(Q\): depth at most \(\lceil\log_2 k\rceil+1\).\\
Direct 2~\cite{Zhai2026} & Same coeff.\ input, native output basis & \(k(n-1)+k\) w/ preproc. & \(kL+n(k-1)(L-1)\) XORs. Preproc.\ then balanced sums: same depth bound.\\
\midrule
\multicolumn{4}{@{}l}{\emph{Proposed systematic circular-shift encoders (systematic input)}}\\
Successive diff.\ (Alg.~\ref{alg:rec}) & Systematic, consecutive powers, step \(s\) (Thm.~\ref{prop:systematic}) & \(\binom{k}{2}+k(n-k)\) & Bound~\eqref{eq:xorschedule}. Unrolled depth \(\le n+k-3+d_Q\) (\(k\ge2\)) or \(\le d_Q\) (\(k=1\)) (Prop.~\ref{prop:depth}).\\
Prescribed, shift sums (Prop.~\ref{prop:given-gab}) & Systematic, arbitrary \(K\)-linear \([I_k\mid B]\), length~\eqref{eq:min-gab-length} & At most \(w_t\) & At most \(L(w_t-1)+\gamma_h\) XORs, depth at most \(\lceil\log_2 w_t\rceil+d_Q\).\\
Prescribed, single shifts (Prop.~\ref{prop:given-gab}) & Systematic, nonzero \(b_{jt}\in\langle z\rangle\), length~\eqref{eq:single-gab-length} & At most \(r_t\) & At most \(L(r_t-1)+\gamma_h\) XORs, depth at most \(\lceil\log_2 r_t\rceil+d_Q\).\\
\bottomrule
\end{tabularx}

\smallskip
\begin{minipage}{\textwidth}\footnotesize
The direct counts use the odd-prime regime of Proposition~\ref{prop:directcost}. Table~\ref{tab:directcircuits} gives depths of the compiled circuits. In the last two rows the lengths minimize over irreducible degree-\(J\) moduli. Here \(w_t\) counts nonzero monomials over all \(p_{jt}\) in~\eqref{eq:gab-systematic}, and \(r_t\) counts nonzero entries in parity column \(t\). For a nonzero parity column, balanced register sums precede one projection of gate count \(\gamma_h\) and depth \(d_Q\). A zero column requires no gates.
\end{minipage}
\end{table*}

\section{Conclusion}\label{sec:conclusion}
This paper established a unified framework for quotient-linear MRD codes on a fixed length-\(L\) circular-shift register. Under any identity- and product-preserving linear interface, the packet modulus \(h\mid x^L-1\) governs both capacity and decoding: \(\deg h\) sets the packet size, the smallest irreducible factor degree \(\rho_h\) bounds the column count \(n\), and for the constructed quotient Moore codes the factorization of \(h\) yields a residue-field unique decoder up to radius \(\lfloor(n-k)/2\rfloor\). On consecutive powers, Algorithm~\ref{alg:rec} eliminates matrix inversion and achieves systematic encoding for every coprime Frobenius step \(s\): it cuts XOR gates by \(6.9\%\)--\(70.8\%\) relative to \(S\)-transform direct encoders on small benchmarks, while global pair sharing uses \(2.74\)--\(6.30\) times as many gates on three larger-packet benchmarks. Algebraically, the parity algebra \(D\) partitions arbitrary quotient-linear MRD codes into three disjoint classes---field (\(K\)-linear, and generalized Gabidulin on quotient Moore codes), reduced non-field (field-linear stacks without a single-\(K\)-linear representation), and nonreduced (excluding independent extension-field-linear MRD stacks). Conversely, when \(L\) may vary, every prescribed systematic \(K\)-linear code is realizable. For the odd-packet sparse-trinomial consecutive-power family \(J=3\cdot 7^{a-1}\), Algorithm~\ref{alg:rec} achieves \(O(nkJ)\) XOR gates.

\appendices
\section{The parity coefficient algebra and the short register}\label{app:identity}
\subsection{Change of information coordinates}
\begin{lemma}\label{lem:inverse-closed}
Let \(\mathcal A\) be a unital \(F\)-subalgebra of \(\operatorname{End}_F(W)\) for a finite-dimensional \(F\)-vector space \(W\). If \(T\in\mathcal A\) is invertible on \(W\), then \(T^{-1}\in\mathcal A\).
\end{lemma}
\begin{proof}
Since \(T\) is invertible, its characteristic polynomial has a nonzero constant term. Multiplying the Cayley--Hamilton identity at \(T\) by \(T^{-1}\) expresses \(T^{-1}\) as a polynomial in \(T\) over \(F\), which lies in \(\mathcal A\).
\end{proof}

\begin{proof}[Proof of Proposition~\ref{prop:parity-invariant}]
Puncturing \(\mathcal C\) to its first \(k\) columns is an \(F\)-linear isomorphism onto \(W^k\), because any codeword in its kernel has rank at most \(n-k\) while both spaces have dimension \(Jk\). Set \(\mathcal A=\mathcal A(\mathcal C)\). Under a column transformation \(V\in\GL_n(F)\), each new column is a sum of old information packets with operator coefficients in \(\mathcal A\), so the map \(H\) from the old information packets to the first \(k\) new columns belongs to \(M_k(\mathcal A)\). Because \(V\) preserves rank, the same puncturing argument shows that \(H\) is invertible on \(W^k\), and Lemma~\ref{lem:inverse-closed} places \(H^{-1}\in M_k(\mathcal A)\). Composing the new parity maps with \(H^{-1}\) therefore keeps every block inside \(\mathcal A\); applying the same argument to \(V^{-1}\) yields equality of the algebras. Under a uniform packet basis change \(U\in\GL_J(F)\), every parity operator \(T\) is conjugated to \(UTU^{-1}\), giving \(\mathcal A(U\mathcal C V)=U\mathcal A(\mathcal C)U^{-1}\).

If \(\mathcal C\) admits a \(K\)-linear representation, then in suitable packet coordinates every systematic parity operator acts as multiplication by a scalar in \(K\); these scalars generate a finite unital subring of \(K\), which is a field. Conversely, if \(\mathcal A\) is a field, its action makes \(W\) an \(\mathcal A\)-vector space, so \(d=[\mathcal A:F]\) divides \(J\). Embedding \(\mathcal A\) into \(K\) over \(F\) and identifying \(W\) with \(K\) by matching bases over this subfield turns every parity operator into scalar multiplication in \(K\), yielding a \(K\)-linear representation of the systematic code.
\end{proof}

\subsection{Recovering the normalized evaluation points}
Over a finite field, the entries of an evaluation tuple normalized to first entry \(1\) generate the smallest defining subfield of a Gabidulin-like code~\cite[Prop.~4.4]{LiebholdNebe2016}. We extend this recovery from the systematic parity entries to any finite product of finite fields.

\begin{lemma}\label{lem:gab-residues}
Let \(T=\prod_r \mathbb F_{q^{m_r}}\) be a finite product of finite extensions of \(F\), let \(s\ge1\) satisfy \(\gcd(s,m_r)=1\) for every \(r\), and let \(u=(1,u_1,\ldots,u_{n-1})\in T^n\) have \(F\)-linearly independent entries in every field component. For any \(1\le k<n\), the \(F\)-subalgebra of \(T\) generated by the parity entries of its step-\(s\) systematic Moore generator equals \(F[u_1,\ldots,u_{n-1}]\).
\end{lemma}
\begin{proof}
Extend scalars to an algebraic closure \(\overline F\). Each field factor of \(T\) splits into one copy of \(\overline F\) per \(F\)-embedding, so each coordinate of the split product carries an embedded tuple \(v\in\overline F^{\,n}\) that remains normalized and \(F\)-linearly independent. Let \(\tau\) denote entrywise \(q^s\)th powering on \(\overline F^{\,n}\). At a fixed coordinate, the systematic generator determines the row space \(W_0\), from which we define recursively (following the single-field Frobenius-intersection step of~\cite[Cor.~2.8]{LiebholdNebe2016})
\[
 W_0=\operatorname{span}_{\overline F}(v,\tau v,\ldots,\tau^{k-1}v),\qquad
 W_{a+1}=W_a\cap\tau(W_a)
\]
for \(0\le a<k-1\). Because \(\gcd(s,m_r)=1\) and the entries of \(v\) are \(F\)-linearly independent, the first \(k+1\) generalized Moore rows \(v,\tau v,\ldots,\tau^k v\) are \(\overline F\)-linearly independent; induction on \(a\) yields
\[
 W_a=\operatorname{span}_{\overline F}(\tau^a v,\ldots,\tau^{k-1}v),\qquad 0\le a\le k-1.
\]
In particular, \(W_{k-1}=\overline F\,\tau^{k-1}v\) (vacuously so for \(k=1\)). Normalizing its first entry to \(1\) and applying \(\tau^{-(k-1)}\) (on \(\overline F\)) uniquely recovers \(v\).

Consequently, two coordinates of the split product share the same systematic parity entries if and only if they share the same tuple \(v\). In a finite product of copies of \(\overline F\), a set of generators spans as an \(\overline F\)-algebra precisely all functions constant on the equivalence classes where the generators agree: fixing one class and choosing, for each other class, a generator separating the two classes yields an affine polynomial taking value \(1\) on the fixed class and \(0\) on the other, and multiplying these polynomials produces the indicator of the fixed class. Thus the parity entries and the coordinates of \(u\) generate the same algebra after scalar extension, and equality descends to the corresponding \(F\)-subspaces of \(T\).
\end{proof}

\begin{proof}[Proof of Proposition~\ref{prop:consecutive-algebra}]
Let \(D_0=F[(B_s)_{00},\ldots,(B_s)_{k-1,0}]\subseteq D_s\) be the subalgebra generated by the first parity column. Applying Lemma~\ref{lem:gab-residues} to the first \(k+1\) consecutive powers \(1,z,\ldots,z^k\) in the product of residue fields \(A_h/N\) (where \(N\) is the nilradical of \(A_h\)) shows that the image of \(D_0\) in \(A_h/N\) contains \(z\bmod N\). Choose \(v\in D_0\) with \(z-v\in N\) and form the monic polynomial
\[
 H(Y)=Y^k-\sum_{i=0}^{k-1}(B_s)_{i0}Y^i\in D_0[Y].
\]
The linear dependence of column \(k\) on columns \(0,\ldots,k-1\) implies \(H(z^{q^{sj}})=0\) for all \(0\le j<k\). Modulo every irreducible factor \(g_r\mid h\) of degree \(m_r\), these \(k\) roots are distinct: equality of two roots forces \(m_r\mid s(j-j')\) and hence \(m_r\mid(j-j')\) by \(\gcd(s,m_r)=1\), contradicting \(0<|j-j'|<k<n\le m_r\). Hence \(H'(v)\) is a unit in \(A_h\), and Lemma~\ref{lem:inverse-closed} places \(H'(v)^{-1}\in D_0\). Whenever \(v-z\in N^d\), Taylor expansion around \(v\) shows that the Newton update \(v-H(v)/H'(v)\in D_0\) agrees with \(z\) modulo \(N^{2d}\). Since \(N\) is nilpotent, finitely many iterations recover \(z\in D_0\), proving \(D_0=D_s=F[z]=A_h\).
\end{proof}

\subsection{A step-2 code inequivalent to any ordinary Gabidulin code}
To verify that \(s>1\) in Theorem~\ref{thm:ordinary} need not yield an ordinary Gabidulin code, take \(q=2\), \(J=n=5\), \(k=2\), \(s=2\), and an irreducible degree-\(5\) modulus \(h\) so that \(A_h\cong K=\mathbb F_{32}\). Let \(\mathcal C\) be the step-\(2\) code on consecutive powers \(1,z,\ldots,z^4\), and let \(\mathcal C^{[1]}\) denote its coordinatewise squaring image. Direct computation shows \(\dim_K(\mathcal C\cap\mathcal C^{[1]})=0\), whereas every ordinary \((5,2)\) Gabidulin code \(\mathcal C'\) over \(K\) satisfies \(\dim_K(\mathcal C'\cap(\mathcal C')^{[1]})=1\)~\cite[Th.~4.8]{HorlemannMarshall2017}. Letting \(D'\subseteq K\) denote the parity-coefficient algebra of any full-length \(K\)-linear MRD target \(\mathcal C'\), the row-Singleton argument of Theorem~\ref{thm:boundary} (as in Corollary~\ref{cor:ordinary-choice}) forces \(5\le [D':\mathbb F_2]\le 5\), so both \(\mathcal C\) and \(\mathcal C'\) have the full multiplication algebra \(\{M_a:a\in K\}\) as their parity-operator algebra. By Proposition~\ref{prop:parity-invariant}, any packet transformation \(U\in\mathrm{GL}_5(\mathbb F_2)\) satisfying \(\mathcal C'=U\mathcal C V\) (\(V\in\mathrm{GL}_5(\mathbb F_2)\)) must normalize this algebra, hence satisfy \(UM_aU^{-1}=M_{\phi(a)}\) for an \(\mathbb F_2\)-automorphism \(\phi(a)=a^{2^r}\) and thus \(U(a)=U(M_a 1)=c\,a^{2^r}\) with \(c=U(1)\in K^\times\). Together with right multiplication by \(V\in\mathrm{GL}_5(\mathbb F_2)\) (which commutes with both \(K\)-scalars and Frobenius), such maps preserve \(\dim_K(\mathcal C\cap\mathcal C^{[1]})\), strictly excluding ordinary Gabidulin equivalence. The same normalizer argument applies to~\cite[Example~5.10]{HorlemannMarshall2017}, whose parity coefficients generate the full field \(\mathbb F_{256}\), justifying its placement in region~(d) of Fig.~\ref{fig:family-regions}.

\subsection{Construction in the common residue subfield}
To realize Corollary~\ref{cor:ordinary-choice} algorithmically, factor \(h\) over \(F\) and compute \(d_0=\gcd_r\deg g_r\). Sample monic polynomials of degree \(d_0\) over \(F\) and test irreducibility via modular Frobenius powering and gcds; by the density of irreducibles, \(O(d_0)\) trials suffice in expectation. The resulting irreducible polynomial \(H\in F[Y]\) splits completely over each residue field \(K_r=F[x]/(g_r)\) (\(m_r=\deg g_r\)). Randomized polynomial splitting~\cite{CantorZassenhaus1981} finds a root of \(H\) in each \(K_r\), and since \(H\) is separable, Newton iteration doubles the lifting precision from \(g_r^d\) to \(g_r^{\min(2d,u_r)}\) at each step. Combining the lifted roots via the Chinese remainder theorem yields \(w\in A_h\) and the admissible tuple \(1,w,\ldots,w^{n-1}\).

With schoolbook arithmetic, one splitting trial over \(K_r\) on a polynomial of degree at most \(d_0\) uses \(O(d_0^2 m_r\log q)\) operations in \(K_r\) (for modular powering or binary trace evaluation and a gcd), and each \(K_r\) requires at most \(d_0-1\) successful splits with bounded expected trials per split. Since each multiplication or inversion in \(K_r\) costs \(O(m_r^2)\) operations in \(F\), the total expected splitting cost is \(O\bigl(d_0^3\sum_r m_r^3\log q\bigr)\subseteq O(J^6\log q)\). Factoring \(h\) itself uses at most \(O(J)\) degree stages and splits at expected \(O(J^3\log q)\) base-field operations each, and the irreducibility tests, Hensel lifts, Chinese remaindering, and tuple generation all remain within \(O(J^6\log q)\).

\subsection{Projection at powers of seven}
Over \(\mathbb F_2\), the polynomial \(y^3+y+1\) is irreducible with roots of multiplicative order \(7\) in \(\mathbb F_8^\ast\). For \(r=7^{a-1}\), any root \(\xi\) of \(h(x)=x^{3r}+x^r+1\) therefore satisfies \(\xi^{7r}=1\) and \(\xi^r\ne 1\), forcing \(\operatorname{ord}(\xi)=7^a\). Moreover, \(\operatorname{ord}_7(2)=3\) and \(2^3=1+7\); by binomial expansion, the \(7\)-adic valuation satisfies \(v_7(2^{3\cdot 7^j}-1)=1+j\) for all \(j\ge 0\). Because each lift from modulus \(7^j\) to \(7^{j+1}\) multiplies the order of \(2\) by either \(1\) or \(7\), it follows inductively that \(\operatorname{ord}_{7^a}(2)=3r\).

To bound the XOR gates and depth of the projection \(Q\), partition the \(7r\) register positions into \(r\) congruence classes modulo \(r\). Writing the input on one class as \(\sum_{i=0}^6 a_i y^i\) with \(y=x^r\) and reducing via \(y^3=y+1\) yields the three output coefficients of \(1,y,y^2\):
\[
 \begin{aligned}
 &a_0+a_3+a_5+a_6,\quad a_1+a_3+a_4+a_5,\\
 &a_2+a_4+a_5+a_6 .
 \end{aligned}
\]
Evaluating each four-term sum as a balanced two-input XOR tree requires three XOR gates at depth \(2\), so all \(r\) classes together implement the complete polynomial-basis projection \(Q\) in \(9r=3J\) XOR gates and depth \(d_Q\le2\).

\section{Verification of the parameter and circuit comparisons}\label{app:validation}
\subsection{Parameter and register-length verification}
For Fig.~\ref{fig:utilization}, \(J_{\max}\) was cross-checked at every length \(L\) by explicit factorization of \(x^L-1\) and by~\eqref{eq:jmax}. For Fig.~\ref{fig:minlength} and Table~\ref{tab:lengthratios}, \path{data/lengths/enumerate_lengths.py} factors \(2^J-1\), certifies all prime factors via the Lucas test, checks \(\operatorname{ord}_m(2)=J\) via \(2^{J/p}\not\equiv1\bmod m\) for all primes \(p\mid J\), and cross-checks all counts against direct enumeration of odd \(3\le m\le 12360\). In the \(\mathbb F_{16}\) example, direct interpolation and the length-5 and length-15 shift encoders matched across all \(256\) messages.

\subsection{Circuit synthesis, verification, and decoding checks}
Every binary circuit is verified symbolically by propagating linear forms over the \(Jk\) input bits through all two-input XOR gates and matching the output forms against an independently computed generator matrix. Gate depth is one plus the maximum operand depth (primary inputs at depth \(0\)). All multi-input sums in the direct, rowwise, and greedy pair-sharing circuits use depth-balanced XOR trees (merging the two lowest-depth wires, ties by index); the compiler merges identical linear forms and prunes unused gates (serial summation keeps identical gate counts with deeper schedules, e.g., depths \(17,87,52,23\) on \((13,12,9)\) and the three largest Table~\ref{tab:complete} cases).

\begin{itemize}
\item \emph{Tables~\ref{tab:directcircuits} and~\ref{tab:complete}}: Native direct encoders were checked against the Moore generator and its image under \(W=D(I_L+C_L)P\); \(S\)-transform encoders multiply by offline \(S=E^{-1}\) (synthesized by greedy pair sharing) and evaluate only parity columns (Direct~2 appends prefix XOR \(W^{-1}\)). Table~\ref{tab:complete} uses \(h=\Phi_{15}\) in row~1 and \(h=(x^L-1)/(x^D-1)\) for \((L,D)=(15,3),(135,45),(143,1),(255,15)\) in rows~2--5. Verification covered all \(230\) and \(2520\) input basis vectors, respectively.
\item \emph{Tables~\ref{tab:library} and~\ref{tab:fields}}: Table~\ref{tab:library} enumerated all \(116\) admissible pairs \((L,h)\) (odd \(3\le L\le63\), \(\deg h\le12\), irreducible degrees \(\ge4\)), verified both state representations on \(2164\) basis vectors each, and found \(H(12)\) by dynamic programming. In Table~\ref{tab:fields}, the Hankel tuple \((1,\,z,\,z^5+z^2+z,\,z^6+z^5+z^3)\) has bit-packed parity rows \((1874,954)\) and \((954,489)\), yielding \(t=b(\bar m_0+\bar m_1)\), \(t+(a+b)\bar m_0\), and \(t+(b+c)\bar m_1\) via three power-sharing multipliers. Scripts \texttt{data/reproduce.py} and \texttt{data/check\_field\_realizations.py} (and the electronic supplement) reproduce all netlists and counts.
\item \emph{Generalized steps and decoding}: Exhaustive tests at \(q=s=2,J=6,n=3,k=2\) verified minimum rank distance \(2\) across all \(4095\) nonzero messages for both a product of distinct cubics and a squared cubic. For Section~\ref{sec:residue-decode}, the local-ring decoder at \(g=x^4+x+1, h=g^2, L=30, n=4, k=2\) recovered a fixed message across all \(1+255(2^4-1)=3826\) binary error matrices of rank \(\le1\).
\end{itemize}

\subsection{Polynomial-basis codeword examples}
Figure~\ref{fig:gab-words} shows two verified polynomial-basis codewords: the \(\mathbb F_{16}\) message \((1,\alpha^2)\) giving \(g(Y)=Y^2\) and \((1,\alpha^2,\alpha,1+\alpha+\alpha^2+\alpha^3)\) via length-15 shift pairs \((14,5)\) and \((13,14)\), and the length-7 consecutive-point example \(h=x^3+x+1\) mapping \((1+z,\,1+z^2)\) to \(z+z^2\) via \(g(Y)=(z+z^2)Y+(1+z^2)Y^2\) and Algorithm~\ref{alg:rec}.

\begin{figure}[t]
\centering\footnotesize
\begingroup\setlength{\arraycolsep}{2.6pt}\renewcommand{\arraystretch}{1.10}
\begin{tabular}{@{}ccc@{}}
Field evaluation & & Shift encoder \\[4pt]
\(\left(\begin{array}{@{}cc|cc@{}}1 & 0 & 0 & 1 \\ 0 & 0 & 1 & 1 \\ 0 & 1 & 0 & 1 \\ 0 & 0 & 0 & 1\end{array}\right)\) & \(=\) & \(\left(\begin{array}{@{}cc|cc@{}}1 & 0 & 0 & 1 \\ 0 & 0 & 1 & 1 \\ 0 & 1 & 0 & 1 \\ 0 & 0 & 0 & 1\end{array}\right)\) \\[10pt]
\multicolumn{3}{c}{\scriptsize \(\mathbb F_{16}\), \(L=15\), prescribed points} \\[6pt]
\(\left(\begin{array}{@{}cc|c@{}}1 & 1 & 0 \\ 1 & 0 & 1 \\ 0 & 1 & 1\end{array}\right)\) & \(=\) & \(\left(\begin{array}{@{}cc|c@{}}1 & 1 & 0 \\ 1 & 0 & 1 \\ 0 & 1 & 1\end{array}\right)\) \\[6pt]
\multicolumn{3}{c}{\scriptsize \(\mathbb F_8\), \(L=7\), consecutive powers}
\end{tabular}\endgroup

\caption{The same codeword computed by field evaluation and by the shift encoder. Each column is one packet, with coefficients in order of increasing degree down the column. The vertical line separates the two original packets from the parity packets.}\label{fig:gab-words}
\end{figure}

\end{document}